\documentclass[aps,pre,superscriptaddress,twocolumn, longbibliography]{revtex4-1}

\usepackage{amsmath,amssymb,amsfonts,amsthm,mathtools}
\usepackage{bm}

\usepackage{graphicx}
\usepackage{dcolumn}   
\usepackage{color}     
\usepackage{orcidlink}
\usepackage{textgreek} 

\usepackage[version=4]{mhchem}

\usepackage{tikz}
\usepackage[framemethod=tikz]{mdframed}

\usepackage{afterpage}
\usepackage{hyperref}
\hypersetup{
  colorlinks=true,
  linkcolor=blue,
  citecolor=blue,
  urlcolor=blue
}

\begin{document}

\title{\textit{In silico} synthesis of microgels in spherical confinement:
gelation kinetics and structure}
\author{Subhadip Biswas\,\orcidlink{0000-0003-3184-5295}}
\email{subhadip.biswas@cnrs.fr}
\affiliation{Department of Physics and Astronomy, University of Sheffield, Sheffield S3 7RH, UK.}
\affiliation{Institut Charles Sadron, Universit\'e de Strasbourg \& CNRS, 23 rue du Loess, 67034 Strasbourg Cedex, France}

\author{Buddhapriya Chakrabarti\,\orcidlink{0000-0003-2699-4157}}
\email{buddho@ksu.edu}

\affiliation{Department of Physics and Astronomy, University of Sheffield, Sheffield S3 7RH, UK.}
\affiliation{Department of Physics, Kansas State University, 1228 M. L. K. Jr. Drive, Manhattan, KS, 66506, USA.}

\date{\today}

\begin{abstract}
Controlling microgel network topology during synthesis remains challenging. Existing coarse-grained models either impose predefined network connectivity or depend on the initial configuration. We introduce a selective end-terminal cross-linking protocol to synthesise microgels within spherical confinement using flexible bead--spring chains with two distinct reactive ends of functionality $f=4$. This selective bonding prevents primary loops while preserving disordered network connectivity. Gelation exhibits three reproducible kinetic regimes: lag, growth and saturation. The gelation time follows scaling relations with chain length, polymer density and solvent concentration. Chain dynamics exhibit ballistic, subdiffusive and confinement-saturated regimes. The resulting microgels are spherical, with scattering profiles consistent with the fuzzy-sphere model. A solid-sphere reference recovers the Porod law, $S(q)\sim q^{-4}$. The protocol provides direct access to network topology, enabling systematic investigations of how microscopic connectivity governs macroscopic material properties.
\end{abstract}

\maketitle

\section{Introduction}
\label{sec:intro}

Microgels are soft, cross-linked polymer particles that encapsulate solvent and can swell by several orders of magnitude relative to their dry volume~\cite{b:nieves2011,p:vlassopoulos2014}. Because the extent of swelling and associated volume transitions depend on solvent quality, temperature, and pH, microgels possess broadly tunable elastic properties~\cite{p:bertrand2016,p:chivers2019,p:doi2009}. The softness of a microgel can be characterised by $\varepsilon=\Delta F/k_BT$, where $\Delta F$ is a characteristic elastic energy and $k_BT$ is the thermal energy. For a typical nonionic microgel, this ratio is of the order of $10^{4}$~\cite{p:vlassopoulos2014,b:mewis2012}. Unlike hard spheres, microgels can deform, compress and interpenetrate, allowing them to reach much higher effective packing fractions. These properties make microgels useful in a wide range of applications, including drug delivery, tissue engineering, enhanced oil recovery, coatings and filtration~\cite{p:louf2021,p:bai2007,p:lee2019,p:krafcik2017,p:yao2012,p:yao2015,p:klinger2012,p:li2016,p:norioka2021,p:raffaelli2021,p:rudyak2019,p:urich2016,p:zhang2017, p:morozova2016,p:raia2020,p:stevens2015}.

The equilibrium size, elasticity and swelling behaviour of polymer gels are governed by the interplay between network topology, electrostatic interactions and solvent quality~\cite{p:jia2021,p:jia2019,p:morozova2017,p:hua2012,p:mccoy2010,p:muthukumar2024,p:muthukumarReplica1989}. In particular, network properties depend on the cross-link density, the distribution of subchain lengths and the presence of topological defects. For example, primary ($1^{\circ}$) loops do not contribute directly to the elastic response of the network and reduce its effective modulus~\cite{p:zhou2012,p:zhong2016,p:panyukov2019}. Network connectivity also influences molecular mobility and relaxation through crowding and topological constraints~\cite{p:rahalkar2017,p:hoagland1992,p:jia2018,p:jia2023,p:zhao2025,p:zhao2024,p:wang2026}. Although scattering and mechanical measurements provide information about the underlying network~\cite{p:shibayama1992,p:murthy1987}, its detailed topology remains difficult to characterise experimentally. Moreover, controlling the network architecture is challenging because it is largely determined by the synthesis conditions~\cite{p:pich2010}.

Two broad classes of coarse-grained models have been used to construct microgels \textit{in silico}: lattice-based networks and off-lattice self-assembly. Lattice-based models impose a predefined, regular connectivity~\cite{p:kobayashi2014} and do not capture the disordered internal structure of experimental microgels. In contrast, off-lattice models rely on self-assembly and cross-linking of mobile molecular constituents~\cite{p:gnan2017,p:camerin2018,p:rovigatti2019,p:nikolov2018,p:moreno2018}. These models yield disordered polymer networks with more realistic particle morphologies.

An important advance was made by Gnan \textit{et al.}~\cite{p:gnan2017}, who used the self-assembly of bivalent and tetravalent patchy particles under spherical confinement to generate fully bonded, disordered networks with realistic form factors. Biasing the cross-linkers towards the centre of the cavity subsequently gave quantitative agreement with measured core--corona structures~\cite{p:ninarello2019}, including their heterogeneous radial density profiles and scattering form factors~\cite{p:gnan2017,p:camerin2018,p:rovigatti2019}. In this framework, the strand lengths between two cross-links emerge from equilibrium assembly and are exponentially distributed~\cite{p:gnan2017}. In a complementary approach, Moreno and Lo Verso~\cite{p:moreno2018} cross-linked preformed chains carrying randomly placed reactive groups within a spherical cavity, a route that permits both intrachain and interchain bond formation. Strand-length polydispersity influences network elasticity~\cite{p:sorichetti2021}, while primary loops reduce the elastic modulus~\cite{p:zhou2012,p:zhong2016}. These observations raise a natural question of whether strand length can be prescribed and specific loop defects excluded, while retaining disordered connectivity.

\begin{figure}[t!]
 \centering
 \includegraphics[width=\linewidth]{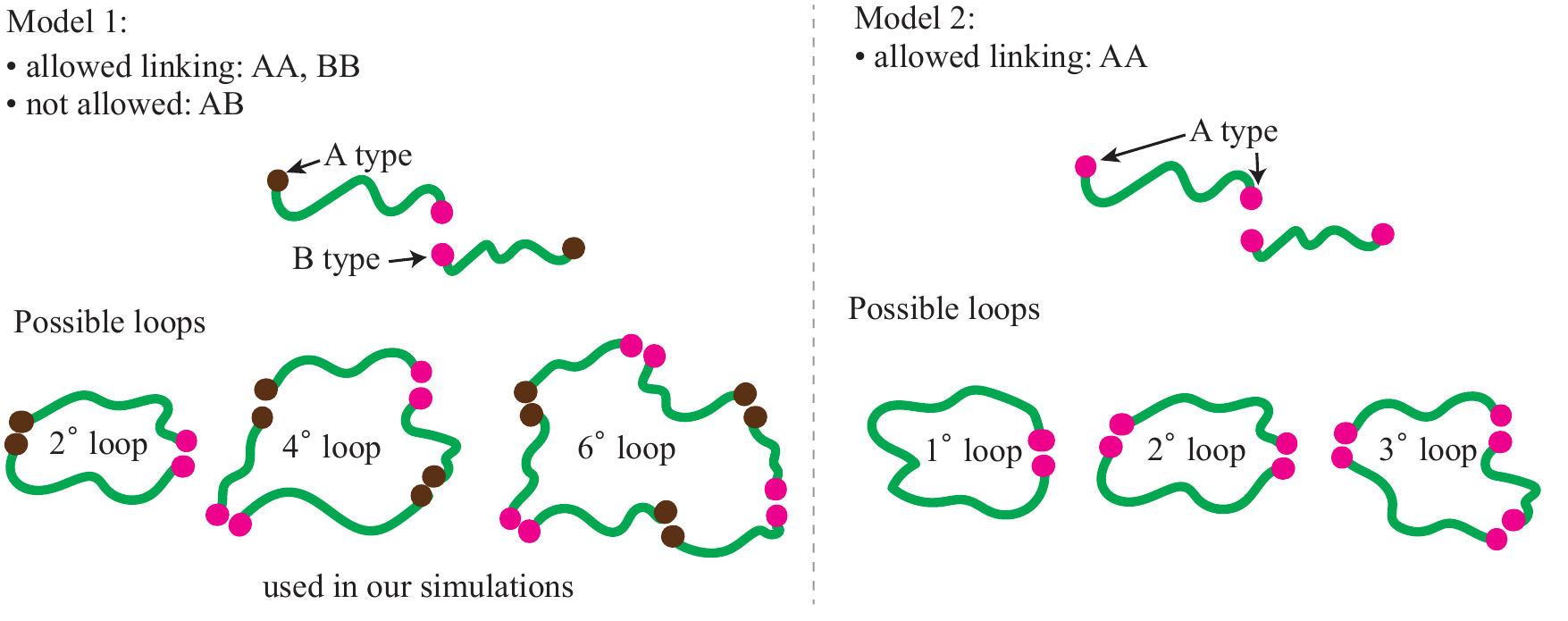}  
 \caption{Cross-linking protocols and resulting network topology. Model~1 (present work): AA and BB bonds are allowed, whereas AB bonds are forbidden. This restricts the network to even-order loops and prevents the formation of primary ($1^{\circ}$) loops. Model~2 (single reactive end type): both ends of a chain can connect to the same node, forming a primary loop.}
\label{fig:node_connectiivty_loops_schematic} 
\end{figure}

We introduce a selective cross-linking protocol to synthesise a single microgel within spherical confinement using flexible bead--spring chains with two distinct reactive ends (A and B) as shown in Fig.~\ref{fig:node_connectiivty_loops_schematic}. Spatial confinement provides a natural means of controlling the geometry and density of polymer networks during their formation~\cite{p:muthukumar2012,p:biswas2026}. The building blocks of our model are preformed flexible chains of monodisperse length carrying two distinct reactive end beads, labelled A and B, each with a maximum functionality of $f=4$. In the reaction process, only bonds between identical end types (AA or BB) are permitted. This selective bonding rule precludes the formation of primary loops and, more generally, all odd-order loops, while preserving disordered network connectivity (Fig.~\ref{fig:node_connectiivty_loops_schematic}). The protocol thus allows us to impose specific topological constraints without prescribing the connectivity of individual junctions. Furthermore, the irreversible, diffusion-controlled association of polymer chains provides direct access to the kinetics of network formation, enabling us to investigate how chain length, polymer density and solvent concentration govern the formation of an individual microgel.

The network grows through the diffusion and bonding of initially dispersed and equilibrated polymer chains. Spherical confinement allows us to control the preparation volume and polymer density independently of the bonding rules. We primarily use an implicit-solvent representation to reduce the computational cost and perform additional explicit-solvent simulations to examine the influence of solvent on gelation kinetics.

The paper is organised as follows. In Sec.~\ref{sec:methods}, we describe the coarse-grained model and the gelation protocol. In Sec.~\ref{sec:results}, we examine the gelation kinetics and establish scaling relations for the gelation time as functions of chain length, confinement and density. We then characterise the chain dynamics during network formation and analyse the equilibrium structure of the resulting microgels. Finally, in Sec.~\ref{sec:discussion}, we discuss the physical implications, limitations and possible extensions of the synthesis protocol. Additional theoretical background, derivations and simulation results are provided in the Supplementary Material (SM).

\begin{figure}[t]
 \centering
 \includegraphics[width=\linewidth]{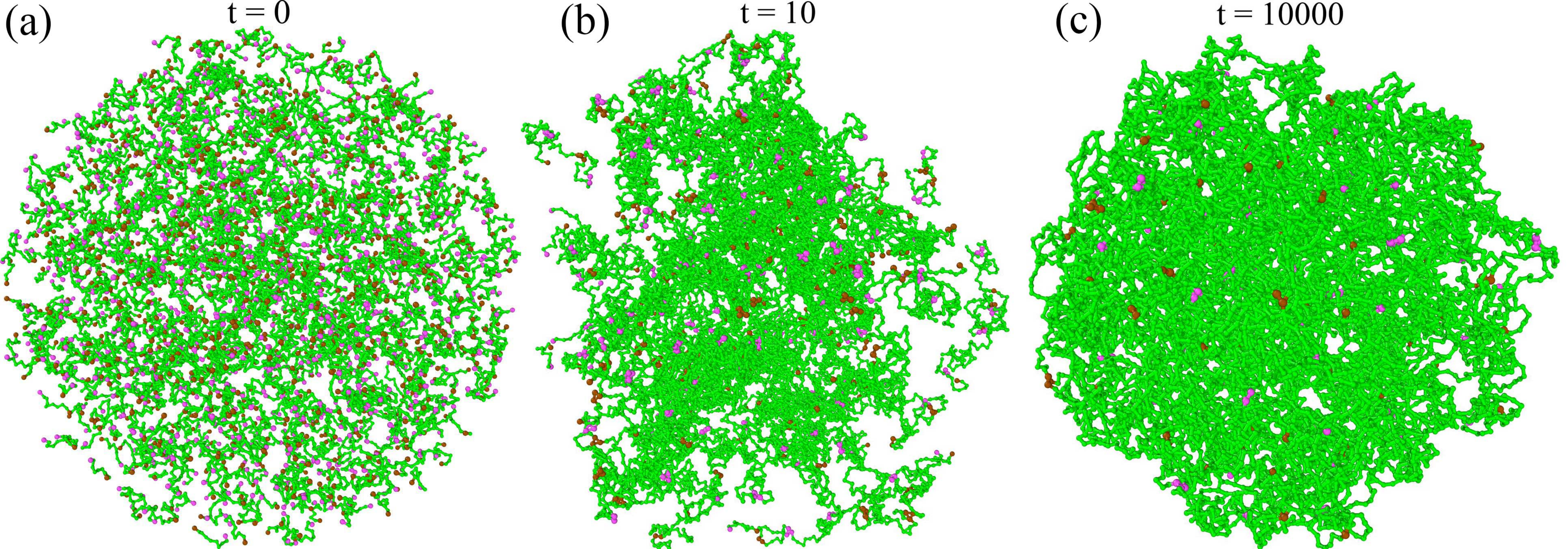}
 \caption{Snapshots of a typical \textit{in silico} gelation run. Chains carry two types of reactive end bead (magenta = A, brown = B); the inert backbone is green.  At $t=0$, the chains are dispersed in the spherical cavity; by $t=10$, like ends that meet form permanent bonds; by $t=10^{4}$, a single spherical microgel has formed with few unreacted ends remaining.}
 \label{fig:ch5_01}
\end{figure}

\section{Model and methods}
\label{sec:methods}

A polymer is modeled as a flexible bead-spring chain consisting of coarse-grained beads of diameter $\sigma$. Non-bonded beads interact through the purely repulsive Weeks--Chandler--Andersen (WCA) potential,
\begin{equation}\label{eq:1.1}
V_{\text{LJ}}(r)=
\begin{cases}
4\epsilon\!\left[\left(\dfrac{\sigma}{r}\right)^{12}-\left(\dfrac{\sigma}{r}\right)^{6}+\dfrac14\right], & r\le r_c,\\[4pt] 0, & r>r_c,
\end{cases}
\end{equation}
with well depth $\epsilon$ and cut-off $r_c=2^{1/6}\sigma$. The bond potential in the Kremer--Grest (KG) model is described by the finitely extensible nonlinear elastic (FENE) potential \cite{kremer1990dynamics},
\begin{equation}\label{eq:1.3}
V_{\text{FENE}}(r)=-\frac{K_b r_0^{2}}{2}\, \ln\!\left[1-\left(\frac{r}{r_0}\right)^{2}\right],
\end{equation}
with spring constant $K_b$ and maximum extension $r_0$. Time is measured in Lennard-Jones units $\tau_{lj}=\sqrt{m\sigma^{2}/\epsilon}$ and the integration step is $\delta t=10^{-3}\,\tau_{lj}$.

The two chain ends are reactive beads of type A and B. To generate a network we require functionality $f>2$; a single crosslink per end ($f\le2$) would only build linear macromolecules. We therefore set $f=4$: each reactive bead forms at most four like--like (AA or BB) bonds. Forbidding the AB reaction eliminates the formation of $1^{\circ}$ loops, in which both ends of one chain close onto a single node (Fig.~\ref{fig:node_connectiivty_loops_schematic}). Chains are kept fully flexible; semiflexibility would break orientational symmetry and is deferred.

Gels are prepared within spherical cavities of radius $R_c$ bounded by a repulsive wall. The number of chains is fixed, with $N_A=N_B=1280$ reactive ends. Increasing $R_c$ therefore reduces the polymer density. We first minimise the energy and then thermalise in the NVT ensemble (using a Langevin thermostat) at $T=3\,\epsilon/k_B$ for $10^{6}$ steps, which yields a uniform density $\rho(\bm r)$ of reactive ends and prevents them from pre-clustering. Gelation proceeds through the formation of permanent bonds between reactive beads of the same type whenever their separation falls within the cut-off distance $R_{\rm cut}=1.1\sigma$. The bond-formation test is applied every $\Delta\tau=10$ steps, allowing the reactive ends to diffuse between successive bonding attempts. The simulation runs for $\tau=10^7,\delta t$. Once a reactive bead forms four bonds ($f=4$), it becomes inert and no longer participates in the reaction.

Most results use the solvent-free representation, which preserves the network structure while eliminating the solvent bath. The mechanical properties of gels prepared this way closely match solvated models~\cite{p:gnan2017,p:nikolov2018}. To investigate the influence of solvent on gelation kinetics, we also perform simulations in the presence of explicit solvent. The solvent beads interact through the WCA potential, while the polymer--solvent interactions are varied to access swollen and collapsed states ~\cite{p:soddemann2001,p:gnan2017,p:camerin2018,p:rovigatti2019}. These are far more expensive and are used for validation only (Appendix Sec.~A2).  Simulations were performed with LAMMPS \cite{thompson2022lammps}. We scanned chain lengths $N_p=10,20,30,40,50$ and fifteen confinement radii per length in the range $R_c=17\sigma$--$55\sigma$ (in $2\sigma$ steps; full table in Appendix Sec.~A2), covering dry densities from $\rho^{*}\lesssim1$ down to $\rho^{*}\approx10^{-2}$. Because gelation is a random process, every state point was run over five independent initial configurations. The gelation percolation times are statistically indistinguishable and are reported as averages with standard deviations. 
\section{Results}
\label{sec:results}

\subsection{Diffusion-controlled conversion}
\label{sec:conversion}

\begin{figure}[t]
 \centering
 \includegraphics[width=0.85\linewidth]{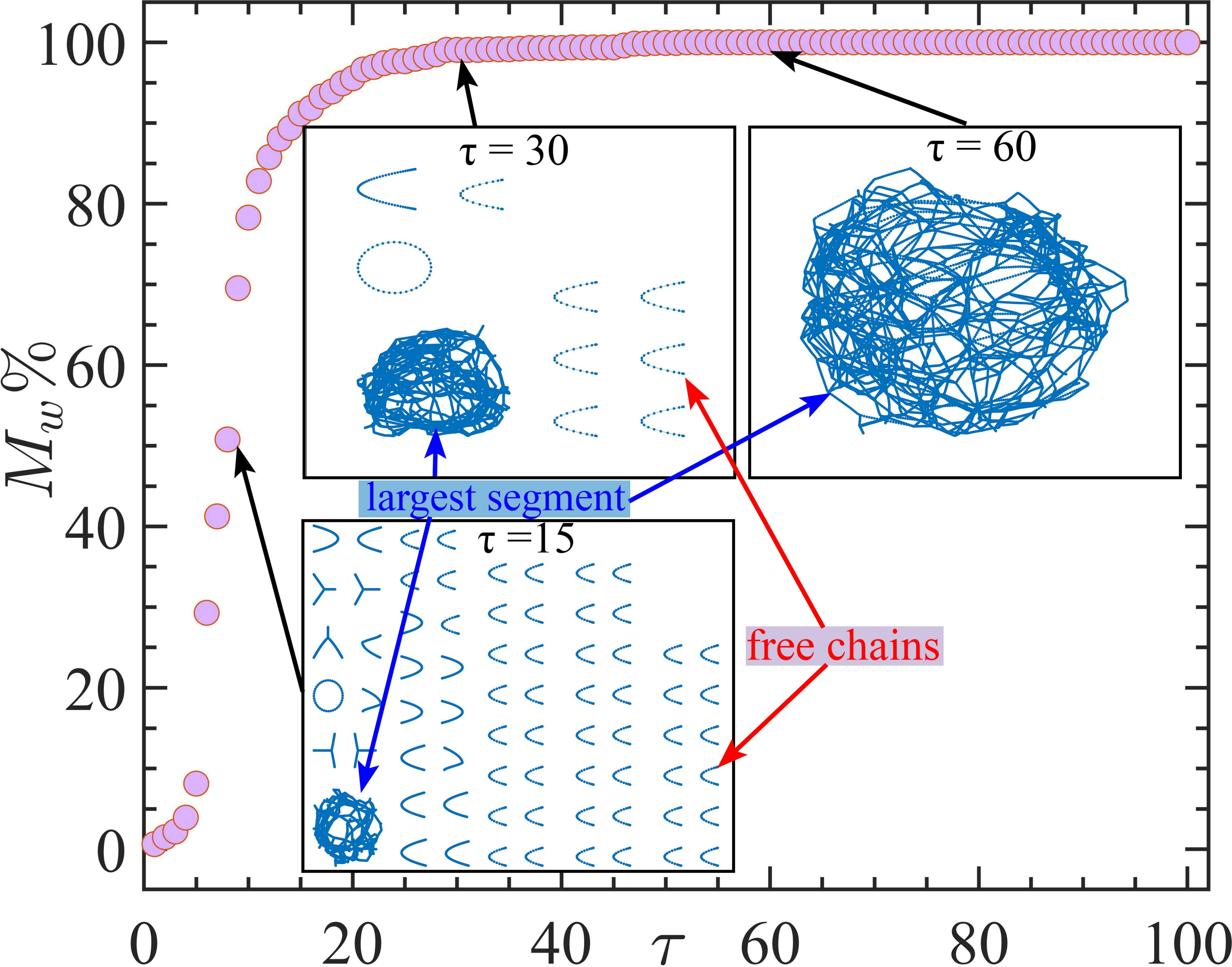}  
 \caption{Molecular-weight fraction $M_w\%$ of the largest cluster during  gelation. Insets: connectivity graphs. Many disconnected chains persist at  $\tau=4$; by $\tau\approx60$ a single spanning network remains, defining the gel  point.}
 \label{fig:sol-gel_transition}
\end{figure}

Our starting configuration at $\tau=0$ is a system of uncrosslinked linear polymer chains randomly distributed within the spherical cavity. As the chains diffuse, reactive ends of the same type come into contact and form permanent cross-links. The formation of these bonds leads to the growth of a polymer network. We track the molecular weight $M_w$ of the largest cluster and define the \emph{gel point} $\tau_c$ as the time at which the entire sol is absorbed into a single spanning cluster ($M_w=100\%$); the algorithm is then run well beyond $\tau_c$ so that the number of newly formed bonds saturates (Appendix Fig.~C8).  Figure~\ref{fig:sol-gel_transition} shows $M_w(\tau)$ together with connectivity graphs at representative times. 

Fig.~\eqref{fig:sol-gel_transition} shows three distinct regimes: (i) a \emph{lag} phase, in which Appendixall clusters form from ends that happen to be nearby; (ii) an \emph{exponential} growth phase, in which clusters diffuse and coalesce; and (iii) a \emph{plateau}, in which the remaining reactive ends saturate. The crossover from reaction-limited to diffusion-controlled growth occurs at a characteristic time $\tau_r$~\cite{p:han1987}. Note that even at $\tau_c$ the network is not fully connected  many dangling ends remain because node functionalities are not yet saturated  which is why post-gel bonding must be followed to the plateau.

To test whether the kinetics is captured by classical cure-reaction theory we fit the conversion $\mathcal{A}(\tau)$ (with $\mathcal{B}=1-\mathcal{A}$ the sol fraction) to
\begin{equation}\label{eq08}
\frac{d\mathcal{A}}{d\tau}=(k_1+k_2\mathcal{A}^{\,n})\,\mathcal{B}^{\,m},
\end{equation}
solving Eq.~\eqref{eq08} by a fourth-order Runge--Kutta scheme and optimising the rate constants $k_1,k_2$ and exponents $m,n$. The theory tracks the simulation data across chain lengths and densities (Appendix Fig.~C7). We find $k_1\ll k_2$, with $k_2$ varying only weakly with dry density, and nearly density-independent exponents $m\approx1.8$, $n\approx1.2$. These reproduce the data but sum to $m+n\approx3.0$, rather than the value $m+n\approx2$ assumed in the standard cure model~\cite{p:ryan1979,p:sourour1976}; the agreement is closest for longer chains ($N_p>10$) and lower densities.

The cumulative number of new bonds grows as a power law $\tau^{\gamma}$ before saturating (Appendix Fig.~C8). At the end of gelation, $\sim\!4000$ bonds form from the $2560$ reactive ends \emph{irrespective} of chain length $N_p$. For fixed $N_p$, $\gamma$ increases with confinement radius $R_c$; at fixed sol density, $\gamma$ is independent of $N_p$, with only the growth/saturation crossover time depending on the parameters.

\subsection{Gelation-time scaling}
\label{sec:scaling}

\begin{figure}[h!]
 \centering
 \includegraphics[width=\linewidth]{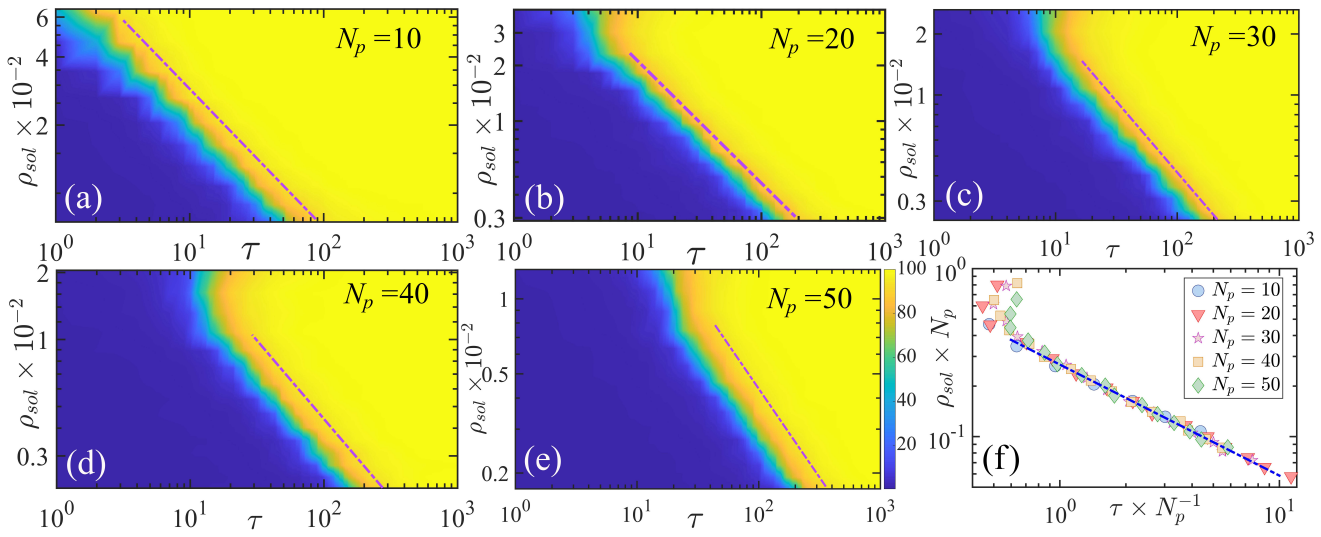}
 \caption{(a)--(e) Conversion contours versus density $\rho_{sol}$ and time  $\tau$; dark regions mark early conversion, bright regions completion. (f) Data  collapse of the $95\%$-conversion contour after rescaling $\tau\to\tau/N_p$ and  $\rho_{sol}\to\rho_{sol}N_p$, giving the exponent $\alpha\approx2/3$ of  Eq.~\eqref{eq:tau-scaling}.}
 \label{fig:contour_datacollapse}
\end{figure}

To extract the kinetics systematically we represent conversion as a function of time and density in a contour plot for each $N_p$ (Fig.~\ref{fig:contour_datacollapse}). Denser systems and shorter chains complete gelation sooner; dilute systems display a prolonged lag phase. Taking the $95\%$-conversion contour and rescaling the time axis by $N_p^{-1}$ (motivated by the Rouse diffusion constant $D_R=k_BT/N_p\xi$) and the density axis by $N_p$ collapses the data, yielding
\begin{equation}\label{eq:tau-scaling}
\tau\sim\rho_{sol}^{\alpha}\,N_p^{\,1+\alpha},\qquad \alpha\approx \tfrac{2}{3},
\end{equation}
in the linear regime, breaking down at high density.

Explicit-solvent runs (short chains $N_p=20$; Appendix Fig.~D9) reproduce the same three regimes but with a longer lag phase and conversion time. Rescaling time by $\rho_{sol}^{3/2}(1-c/\rho^{*})$  with $c$ the solvent concentration and $\rho^{*}\approx0.6$ near the spherical packing fraction  collapses dry and wet data together, so that $\tau\sim\rho_{sol}^{-3/2}(1-c/\rho^{*})^{-1}$. The collapse indicates a strong, separable coupling between chain density and solvent quality in setting the gelation time.

\subsection{Chain dynamics during conversion}
\label{sec:msd}

\begin{figure}[h!]
 \centering
 \includegraphics[width=0.95\linewidth]{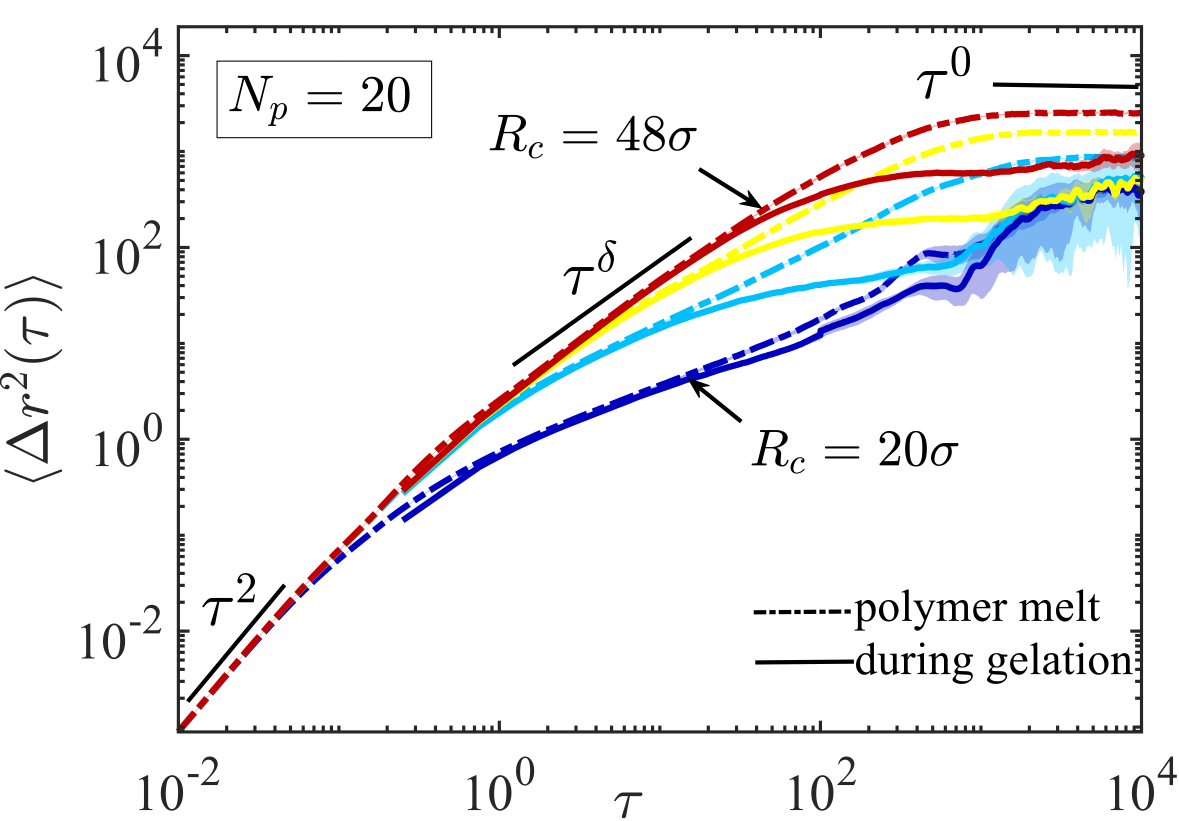}
 \caption{MSD during gelation (solid) compared with a non-reacting polymer melt  in the same cavity (dashed), $N_p=20$; shaded bands are standard deviations over independent runs. Gelation causes the MSD to deviate from diffusive behaviour as chains are arrested by the growing network.}
 \label{fig:compare_gel_free_chain_MSD}
\end{figure}

The mean-square displacement (MSD), $\langle\Delta r^{2}(\tau)\rangle=\langle|\bm r(\tau)-\bm r(0)|^{2}\rangle$, of the chains during gelation exhibits three regimes (Fig.~\ref{fig:compare_gel_free_chain_MSD}). At early times motion is ballistic, $\langle\Delta r^{2}\rangle\sim\tau^{2}$. This is followed by a subdiffusive regime $\langle\Delta r^{2}\rangle\sim\tau^{\delta}$ whose exponent decreases with density; dense systems show large fluctuations consistent with transient entanglement/topological constraints, while dilute systems approach free diffusion ($\delta\approx1$). At long times the MSD saturates at the confinement scale $\sim(2R_c)^{2}$, the squared cavity diameter, as for confined molecular diffusion~\cite{p:biswaroop2007}. The ballistic-to-diffusive crossover time scales inversely with collision probability and hence increases at low density. Comparing free chains (dashed) with the gelling system (solid), the two coincide until the diffusive regime, where gelation arrests the chains and the MSD plateaus below the free-chain value  a direct dynamical signature of network formation. The behaviour is qualitatively identical across $N_p$ (Appendix Fig.~E10).

\subsection{Equilibrium structure: shape and scattering}
\label{sec:structure}

Because gelation occurs in a spherical cavity, the equilibrium particle is expected to be spherical. We quantify this with the asphericity $\Delta$ and its nature $\Xi$, obtained from the eigenvalues of the gyration tensor (definitions in Appendix, Sec.~A3). Our gels populate the region $\tilde{\Delta}=2\sqrt{\Delta}\to0$ of shape space, with near-equal diagonal and vanishing off-diagonal components of the gyration tensor: they are spherical, with small realisation-to-realisation deviations toward mildly ellipsoidal shapes (Appendix, Fig.~S11). This justifies treating the particle as a sphere when analysing its swelling and elasticity. 

Microgel structure is measured experimentally through the scattering structure factor $S(q)$. For an isotropic object,
\begin{equation}\label{eq:sq}
S(q)=\frac{1}{N^{2}}\sum_{i,j=1}^{N}\frac{\sin(qR_{ij})}{qR_{ij}},
\end{equation}
which we evaluate directly from the coordinates (derivation and the equivalent complex form in Appendix Sec.~A3). As a consistency check, a uniformly filled solid sphere reproduces the Porod law $S(q)\sim q^{-4}$ at large $q$ (Appendix Fig.~F12), the signature of a smooth, uniformly dense surface~\cite{p:schaefer2007}; this same decay characterises the collapsed (deswollen) gel.

\begin{figure}[t]
 \centering
 \includegraphics[width=0.9\linewidth]{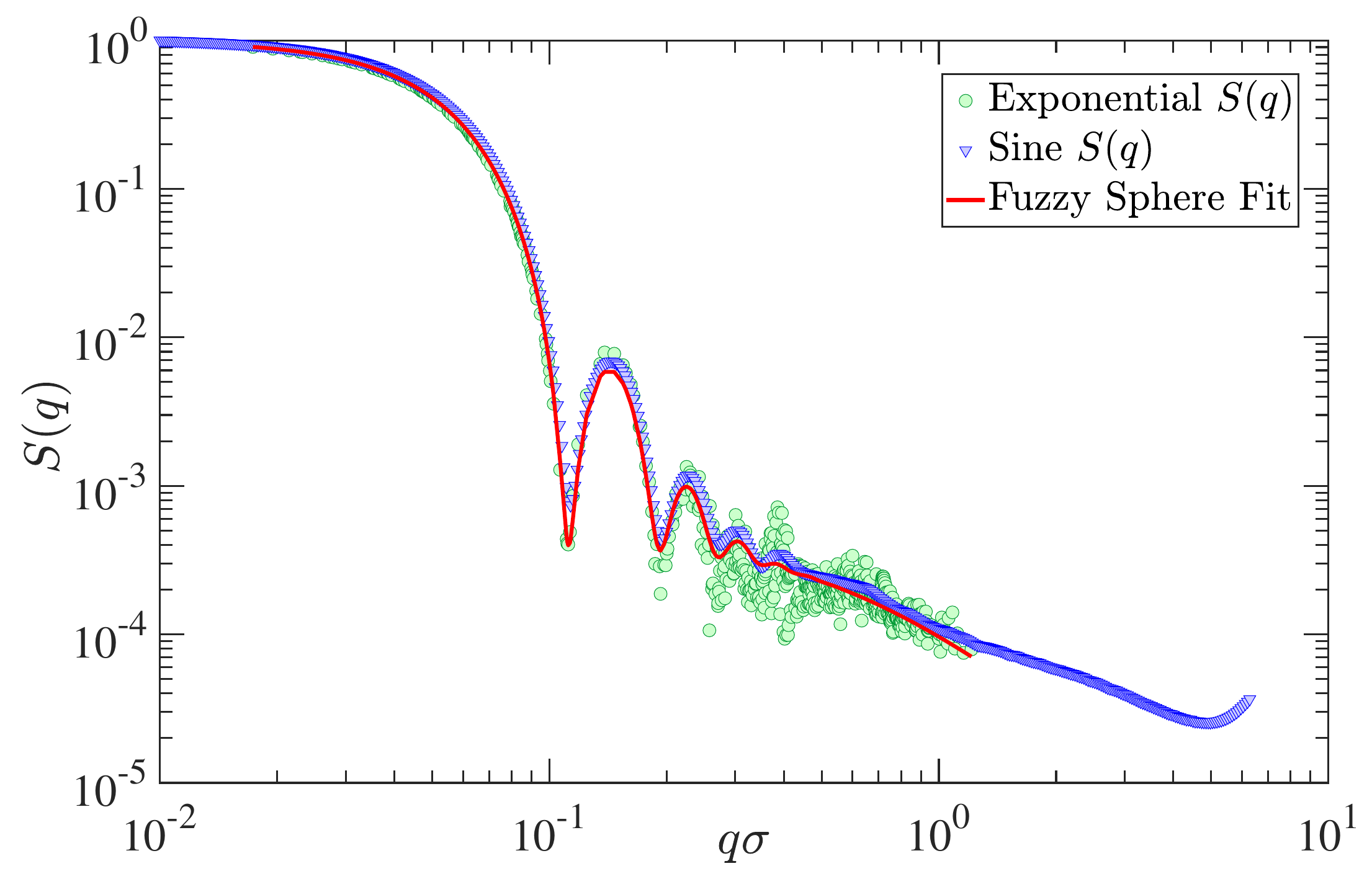}
 \caption{Structure factor of an equilibrium microgel ($N_p=20$, $R_c=30\sigma$).  Blue circles: $S(q)$ from simulation via Eq.~\eqref{eq:sq}. Red line:  fuzzy-sphere fit, Eq.~\eqref{eq:fuzzy_gel}, with $R\approx40$,  $\sigma_f\approx3.6$, $I_0\approx4\times10^{-4}$, $\xi\approx1.8$.}
 \label{fig:structure_factor_fit_gel_1}
\end{figure}

In the swollen state the particle is not uniform but has a dense core and a diffuse corona. Its structure factor is captured by the fuzzy-sphere model~\cite{p:barbero2002,p:stieger2004}, a sphere of radius $R$ with a smeared surface plus a Lorentzian term for network inhomogeneities,
\begin{equation}\label{eq:fuzzy_gel}
S(q)=\left[\frac{3\big(\sin(qR)-qR\cos(qR)\big)}{(qR)^{3}}\,
e^{-(q\sigma_f)^{2}/2}\right]^{2}+\frac{I_0}{1+(\xi q)^{2}}.
\end{equation}
Equation~\eqref{eq:fuzzy_gel} fits the simulated $S(q)$ well (Fig.~\ref{fig:structure_factor_fit_gel_1}); the first peak, whose position scales as the inverse particle radius, yields a size consistent with the direct measurement, so scattering can be used to extract the microgel size. The pair correlation function has its first peak at $r=\sigma$ (nearest-neighbour contact) and a distorted second peak near $2\sigma$, characteristic of an amorphous, solid -like packing rather than a simple liquid (Appendix Fig.~C7). Because the core density is $\rho^{*}<1$, $g(r)$ does not saturate to unity.

\section{Discussion}
\label{sec:discussion}

In this work, we have developed a coarse-grained protocol to synthesise a single microgel \textit{in silico} through the confined step-growth of flexible polymer chains. Each chain carries two distinct reactive ends of functionality $f=4$. Forbidding the AB reaction prevents the formation of primary ($1^{\circ}$) loops, which are elastically inactive defects that reduce the network modulus~\cite{p:zhou2012,p:zhong2016,p:panyukov2019}. Recent studies on associative polymer solutions have highlighted the role of network connectivity and loop formation in determining the sol--gel transition and deviations from mean-field gelation theories~\cite{p:chen2025,p:chen2026}. The absence of primary loops in our model allows us to investigate the role of higher-order loops and spatial correlations in network formation independently of primary-loop defects. At the same time, selective bonding between reactive ends allows for disordered node connectivity, unlike regular lattice networks or fixed-valency star networks. The spherical confinement controls the geometry and polymer density during gelation. Furthermore, growing the network from a thermalised and uniformly distributed ensemble of polymer chains reduces the dependence on the initial configuration. This is particularly important in self-assembly protocols, where the initial configuration may influence the resulting network architecture and its mechanical anisotropy~\cite{p:gnan2017,p:camerin2018,p:rovigatti2019}.

The gelation kinetics exhibit three distinct regimes: an initial lag phase, an exponential growth regime and a plateau. These regimes are reproducible across independent realisations and are quantitatively described by a cure-reaction rate equation. The dependence of gelation time on chain length, polymer density and solvent concentration suggests that network formation is governed by the diffusive motion of chains and their reactive ends. This is further reflected in the mean-square displacement of the chains, which exhibits ballistic, subdiffusive and confinement-saturated regimes. As cross-linking proceeds, the growing network increasingly restricts chain mobility. The comparison with non-reacting chains provides a dynamical signature of network formation.

The equilibrium microgels are nearly spherical and exhibit an amorphous internal structure. Their scattering profiles are well described by the fuzzy-sphere model, consistent with a dense core surrounded by a diffuse corona containing dangling chain ends~\cite{p:antonietti1988,p:scotti2019,p:stieger2004}. This morphology is not naturally reproduced by regular lattice-based networks~\cite{p:kobayashi2014}. In the solid-sphere limit, the scattering profile recovers the Porod law, $S(q)\sim q^{-4}$. The protocol therefore combines control over microscopic network connectivity with a realistic particle morphology.

Several aspects of the present model require further investigation. The protocol is designed to synthesise a single microgel, unlike precipitation polymerisation, where multiple particles nucleate simultaneously~\cite{p:pich2010}. This restriction allows for direct control over the geometry and density during synthesis. We have also considered fully flexible polymer chains. Introducing chain stiffness would influence loop formation, gelation kinetics and the elastic properties of the resulting network. From a kinetic perspective, the fitted cure-reaction exponents yield $m+n\approx3$, which differs from the value of $2$ commonly assumed in the standard cure-reaction model. The physical origin of this deviation remains unclear. Furthermore, the density dependence of the gelation time obtained from the implicit-solvent simulations [$\alpha\approx2/3$, Eq.~\eqref{eq:tau-scaling}] differs from that obtained through the solvent-dependent scaling relation $\tau\sim\rho_{sol}^{-3/2}(1-c/\rho^{*})^{-1}$. Establishing a consistent scaling description across these two representations remains an open question. A systematic scaling analysis of the bond-formation kinetics also remains to be explored.

An important advantage of the present approach is that the complete network connectivity is accessible at the microscopic level. This allows for a systematic characterisation of node connectivity, subchain length distributions, loop statistics and mesh sizes, which are difficult to obtain experimentally. The model thus provides a controlled framework for investigating how microscopic network topology determines the macroscopic mechanical response of microgels \cite{biswas2026inprep}. Beyond spherical particles, the protocol could be extended to more complex geometries, including hollow, thin-shell and patterned gels, as well as origami- and kirigami-inspired elastic architectures~\cite{p:mahadevan2005,p:choi2019,p:dudte2016,p:schenk2013,p:trimble2021}.

\begin{acknowledgments}
BC thanks the Isaac Newton Institute for hospitality during July - Dec 2023 when part of this work was completed. This work was supported by the Isaac Newton Institute of Mathematical
Sciences, Cambridge, during the programme [SPL03] and by EPSRC grant number EP/Z000580/1.\\
\noindent{\bf Special Note:} BC expresses his heartfelt gratitude to M. Muthukumar for the invaluable time spent in his group during 2008--09, and for the guidance, encouragement, and support he received during that period. He also fondly acknowledges his former groupmates, with whom he forged lifelong friendships. The experience left a lasting impression on him, both personally and professionally, and continues to hold a special place in his scientific journey.
\end{acknowledgments}

\appendix
\section{Theoretical background of gelation}
\label{si:theory}

\setcounter{figure}{0}
\renewcommand{\thefigure}{\thesection\arabic{figure}}
\subsection{Sol--gel transition and network topology}
\label{si:solgel}

Single or branched polymers are soluble; once a reactive site of one molecule bonds to another, clusters grow but remain soluble (the ``sol'')~\cite{b:rubinstein2003}. As the reaction proceeds, one cluster eventually spans the system: it can swell or deswell but no longer dissolves. This is the sol--gel transition, and the critical point at which the spanning cluster first appears is the gel point. Viscosity and elasticity change sharply across the transition~\cite{p:tung1982}: the storage and loss moduli $G'(\omega)$ and $G''(\omega)$ cross at the gel point, where stress relaxation follows a $\tau^{1/2}$ power law~\cite{p:winter1987,p:chambon1987}, and two distinct scaling regimes bracket the transition~\cite{p:vernon2001,p:tanaka2001}. In our simulations we instead locate the gel point structurally, as the time at which the entire sol is absorbed into a single spanning cluster (main text, Sec.~III~A).

Networks may be regular (uniform) or random (heterogeneous), and are classified by their bonds: colloidal gels from attractive particles, low-mass gels from hydrogen or covalent bonds, and biopolymer gels such as the cytoskeleton from protein-crosslinked filaments~\cite{p:oh2009,p:clark1996,p:broedersz2010}. Covalent (chemical) crosslinks are thermally unbreakable, whereas thermoreversible gels break when $k_BT>\Delta E$~\cite{b:tanaka2011,b:guenet1992,b:nijenhuis1997}. Our model is chemically crosslinked.

Following Flory~\cite{p:flory1982,p:flory1985,p:flory1977,p:flory1950}, a network is characterised by the number of nodes (crosslinks) $\mu$, subchains $\nu$, dangling ends $\nu_{end}$, cycle rank $\xi$ and functionality $f$. Graph theory gives~\cite{b:tanaka2011}
\begin{eqnarray}
\nu &=& (\mu f+\nu_{end})/2, \label{eq:nu}\\
\xi &=& \nu-(\mu+\nu_{end})+1. \label{eq:xi}
\end{eqnarray}
For a network with no dangling ends and $\nu-\mu\gg1$, the phantom-network elastic modulus is~\cite{p:flory1982,b:tanaka2011,b:rubinstein2003}
\begin{equation}
G=(\nu-\mu)k_BT\equiv\xi k_BT, \label{eq:affinechainG}
\end{equation}
so each independent cycle contributes $k_BT$. Figure~\ref{fig:ch5_05} verifies Eqs.~\eqref{eq:nu}--\eqref{eq:xi} on model networks: for connected Olympic rings~\cite{p:fischer2015} with $\mu=8$ nodes and $16$ edges the cycle rank is $\xi=\nu-\mu+1=9$.

Because our reactive ends are two distinct types (A, B) that only react like with like, a chain cannot close both ends onto the same node, which eliminates $1^{\circ}$ loops. With a single end type, by contrast, such loops proliferate and act as elastically inert defects (main text, Sec.~IV and Fig.~2).

\begin{figure}[t]
 \centering
 \includegraphics[width=\linewidth]{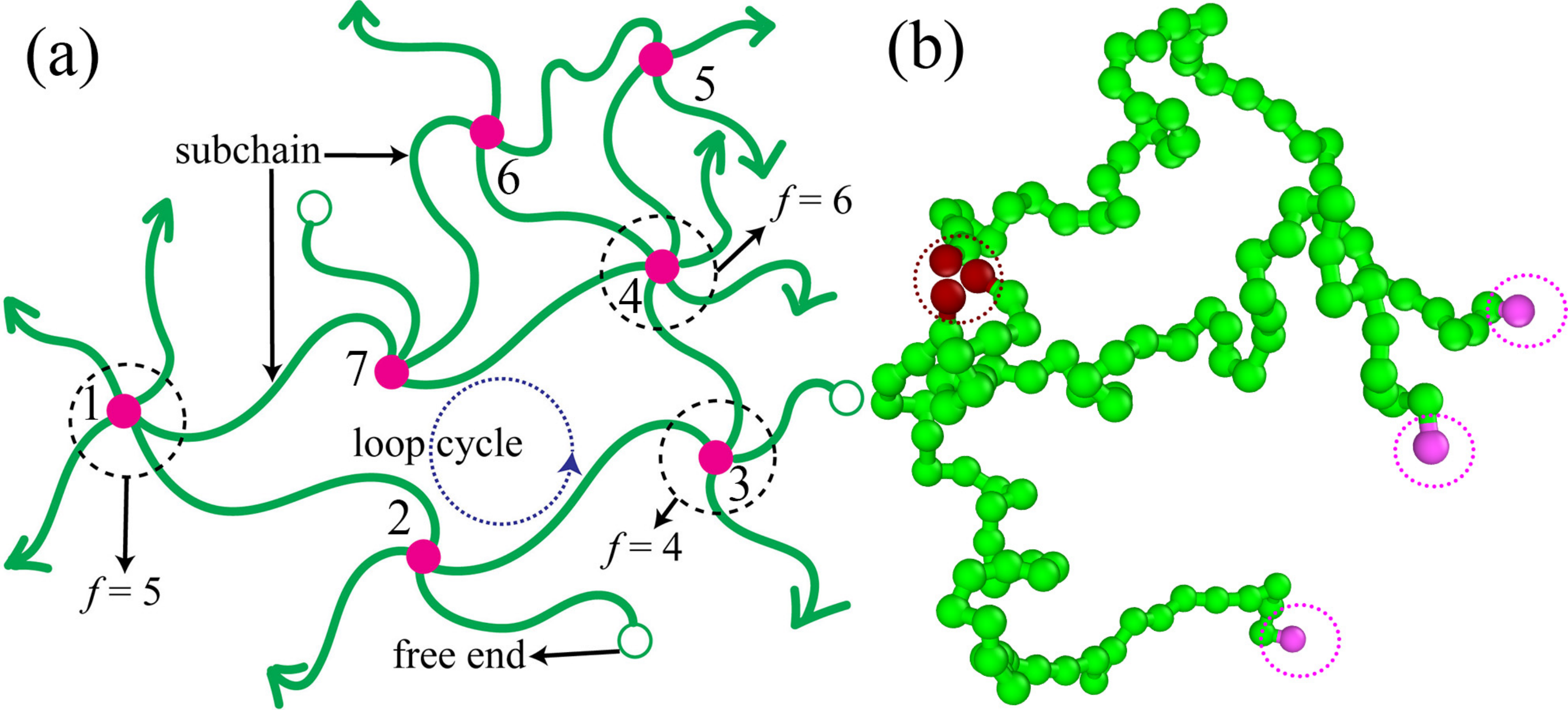}
 \caption{(a) Graph representation of a crosslinked network: green edges are subchains, magenta circles are nodes, hollow circles are dangling ends, and arrows denote connections to the extended network. (b) A network snapshot from simulation; green = inert backbone, magenta = A ends, brown = B ends.}
 \label{fig:ch5_04}
\end{figure}

\begin{figure}[t]
 \centering
 \includegraphics[width=0.9\linewidth]{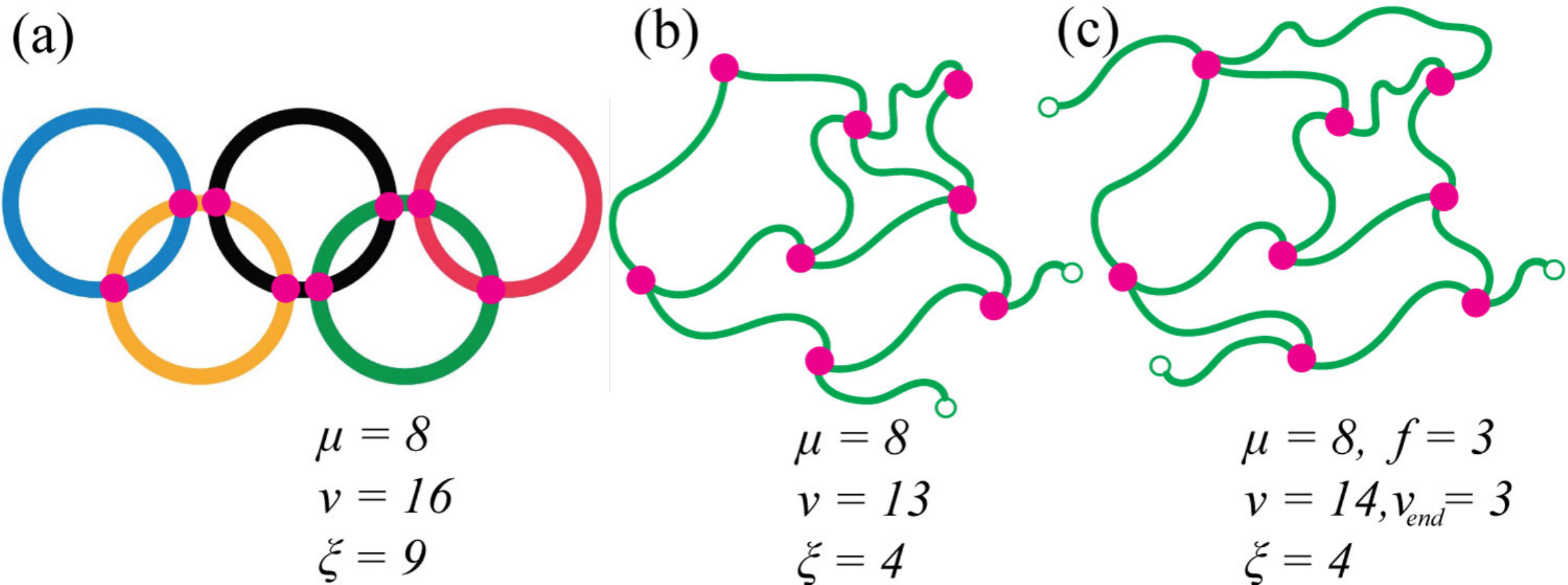}
 \caption{Model networks used to verify Eqs.~\eqref{eq:nu}--\eqref{eq:xi}:  (a) Olympic rings with junctions, (b) multifunctional nodes with dangling loops,  (c) tetrafunctional nodes with dangling ends. Values of $\mu$, $\nu$ and $\xi$  satisfy the graph relations.}
 \label{fig:ch5_05}
\end{figure}

\begin{figure}[t]
 \centering
 \includegraphics[width=0.75\linewidth]{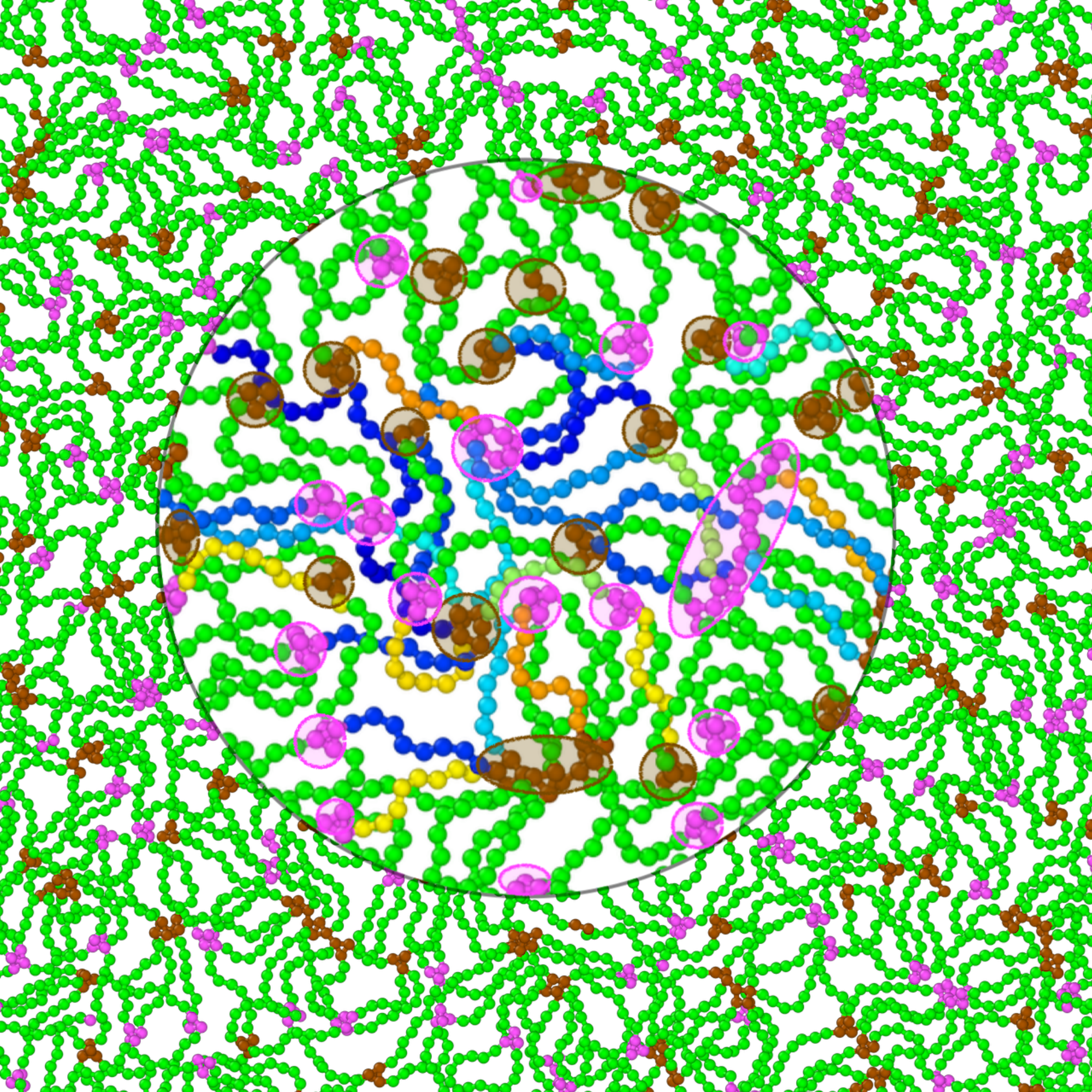}
 \caption{Typical local network connectivity from simulation. Green: inert monomers; magenta: A ends; maroon: B ends. Inset (loupe): aggregation of like ends at node points; subchains are coloured for clarity.}
 \label{fig:ch5_03}
\end{figure}

\subsection{Bethe approximation}
\label{si:bethe}

The long-time structure can be probed by mean-field percolation~\cite{p:herrmann1986}. The Bethe approximation applies to a tree-like network with no intramolecular bonds and uniform reactivity. For tetrafunctional units, let $P(s)$ be the probability that an arm is \emph{not} connected to the infinite network, and $p$ the reaction probability. Summing the two ways an arm can fail to reach the periphery gives
\begin{eqnarray}
P(s) &=& (1-p)+p\,P(s)^{3},\\
0 &=& (P(s)-1)\big(p\,P(s)^{2}+p\,P(s)+p-1\big).
\end{eqnarray}
The nontrivial root is
\begin{equation}
P(s)=\sqrt{\tfrac{1}{p}-\tfrac{3}{4}}-\tfrac{1}{2},\qquad 0\le P(s)\le1.
\end{equation}
Combined with Eq.~\eqref{eq:affinechainG}, the Bethe estimate of the modulus agrees with the percolation result as $p\to1$; it is accurate only at high connectivity, where it predicts an ideal network~\cite{b:sakai2020}.

\begin{figure}[t]
 \centering
 \includegraphics[width=0.85\linewidth]{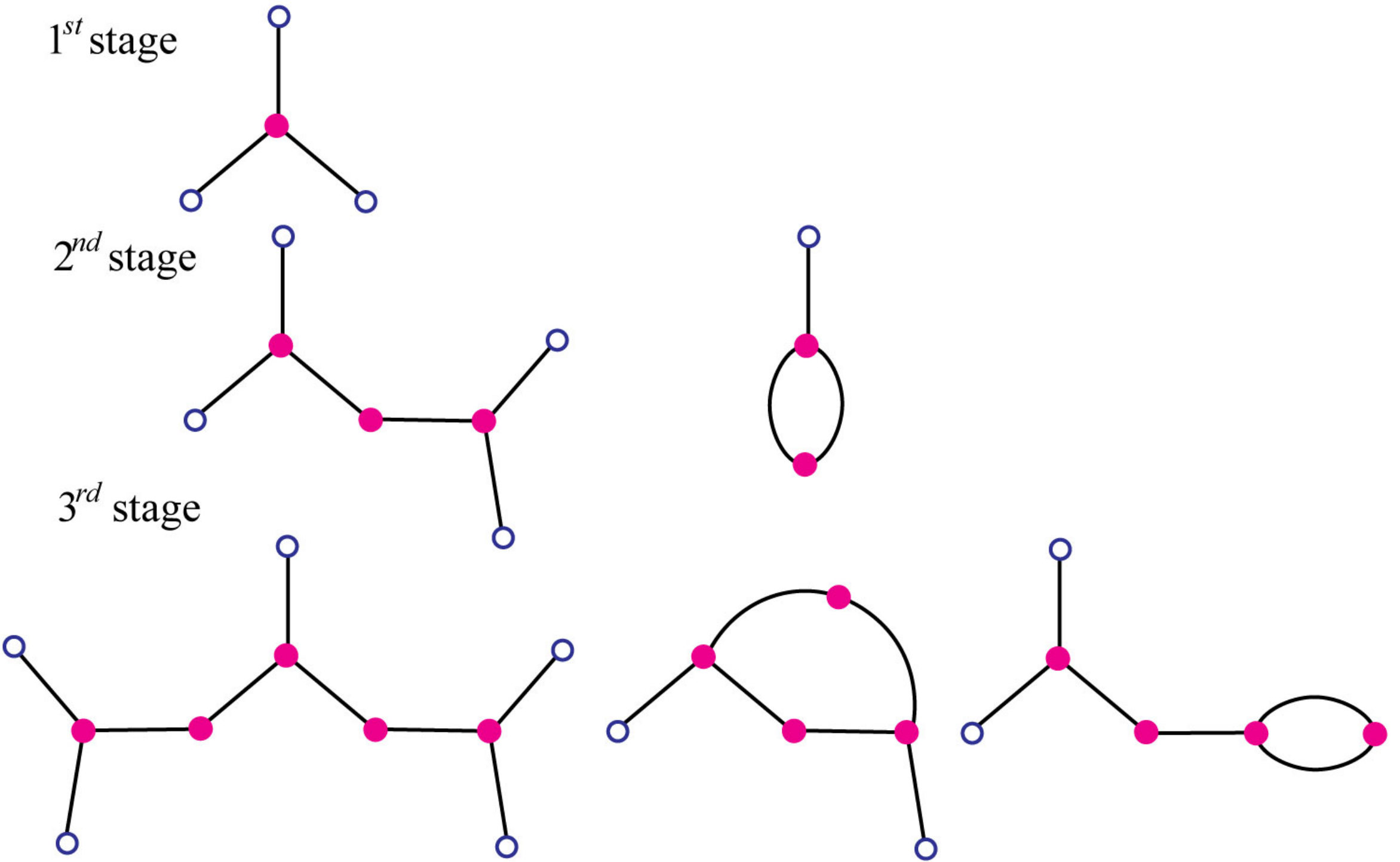}
 \caption{Formation of a trifunctional network. The Bethe approximation retains only the intermolecular connections of the left panel.}
 \label{fig:bethe_lattice}
\end{figure}

\subsection{Flory--Stockmayer and Ziff--Stell kinetics}
\label{si:fs}

Condensation polymerisation is characterised by the size distribution of fragments, described statistically by Flory~\cite{p:flory1942} and Stockmayer~\cite{p:stockmayer1943} under two assumptions: no intramolecular bonds (no rings), and reactivity independent of chain length. The relevant variable is the extent of reaction $p$, not time. Ziff and Stell (ZS)~\cite{p:ziff1980} showed, via Smoluchowski's coagulation equation~\cite{p:smoluchowski1917}, how to obtain the time dependence and the concentrations $\nu_k(t)$ of $k$-mers. Gelation occurs when the second moment diverges,
\begin{equation}
M_2\equiv\sum_k k^{2}\nu_k(t)=\frac{1+2ft}{1-f(f-2)t}
\xrightarrow[t\to t_c]{}\infty,
\end{equation}
for $f>2$, with $t_c=1/f(f-2)$. Nelson \textit{et al.}~\cite{p:nelson2020} extended this to two monomer types (A/B sites) and found a finite-time singularity set by the initial condition and rates.

Using a generating-function solution of Smoluchowski's equation for Flory's model with functionality $f$, Ziff~\cite{p:ziff1980} obtained
\begin{eqnarray}
\frac{dx_s}{dt} &=& -x_s^{2}-x_g\sum_k\big[(f-2)k+2\big]^{2}\nu_k,\label{eq01}\\
\frac{dx_g}{dt} &=& -x_g^{2}+x_g\sum_k(f-2)k\big[(f-2)k+2\big]\nu_k,\label{eq02}
\end{eqnarray}
where $x_s(t)$ and $x_g(t)$ are the concentrations of free reactive groups in the sol and gel. The first term on each right-hand side is the intra-sol reaction; when a $k$-mer joins the gel, $(f-2)k+2$ sol groups are consumed and $(f-2)k$ monomers are added to the gel. These rate equations neglect diffusion, which is crucial for polymers in solution and motivates the diffusion-controlled models below.

\subsection{Diffusion-controlled cure kinetics}
\label{si:cure}

Cure (network-formation) kinetics is described by phenomenological or mechanistic models~\cite{p:yousefi1997}. Phenomenologically, the gel fraction $\mathcal{A}$ (with sol fraction $\mathcal{B}=1-\mathcal{A}$) obeys
\begin{equation}
\frac{d\mathcal{A}}{dt}=(k_1+k_2\mathcal{A}^{\,n})\,\mathcal{B}^{\,m},\qquad m+n\simeq2,
\label{eq08}
\end{equation}
\cite{p:ryan1979}, with Arrhenius rate constants $k=k_0e^{-E/k_BT}$. This is the model fitted in the main text (Eq.~4), where we find $m\approx1.8$, $n\approx1.2$. Curing of unsaturated polyesters proceeds through induction, microgel formation, transition, macrogelation and post-gelation stages, with the gel point marked by an inflection in the cure/glass-transition behaviour~\cite{p:hsu1993,p:lee1994,p:liu1994}.

Mechanistic models resolve the reactive species. Free-radical polymerisation~\cite{b:flory1953,p:stevenson1986} initiates once inhibitors are exhausted. Sourour and Kamal~\cite{p:sourour1976} describe the diffusion-controlled early stage of epoxy/amine cure by
\begin{equation}
\frac{d\alpha}{dt}=(k_1+k_2\alpha)(1-\alpha)(B-\alpha),
\label{eq:6.5.3}
\end{equation}
where $\alpha$ is the reacted fraction and $B$ the initial diamine/epoxide ratio; for $B=1$ this reduces to Eq.~\eqref{eq08} with $m+n=2$. Batch and Macosko~\cite{p:batch1992} added diffusion limitations at high conversion, temperature dependence and inhibitor effects, reproducing isothermal cure experiments. Our protocol follows Flory's picture, in which free sol groups react with the gel while intramolecular crosslinking of gel groups also proceeds~\cite{p:han1987}.

\section{Additional methodological details}
\label{si:methods}

\subsection{Confinement radii and averaging}

For each chain length $N_p$ we used fifteen cavity radii in $2\sigma$ steps (Table~\ref{tab:radii}), spanning dry densities from $\rho^{*}\lesssim1$ to $\rho^{*}\approx10^{-2}$. Each state point was run for five independent initial positions and velocities; averages suppress the numerical noise from the random bonding process, and individual runs are quantitatively consistent. The total number of reactive ends is fixed at $N_A=N_B=1280$ across all runs.

\begin{table}[t]
\centering
\caption{Confinement radii $R_c$ (in units of $\sigma$) used for each chain
length $N_p$.}
\label{tab:radii}
\begin{ruledtabular}
\begin{tabular}{ll}
$N_p$ & $R_c\,[\sigma]$ \\
\colrule
10 & 17,\,19,\,21,\,23,\,25,\,27,\,29,\,31,\,33,\,35,\,37,\,39,\,41,\,43,\,45 \\
20 & 20,\,22,\,24,\,26,\,28,\,30,\,32,\,34,\,36,\,38,\,40,\,42,\,44,\,46,\,48 \\
30 & 23,\,25,\,27,\,29,\,31,\,33,\,35,\,37,\,39,\,41,\,43,\,45,\,47,\,49,\,51 \\
40 & 25,\,27,\,29,\,31,\,33,\,35,\,37,\,39,\,41,\,43,\,45,\,47,\,49,\,51,\,53 \\
50 & 27,\,29,\,31,\,33,\,35,\,37,\,39,\,41,\,43,\,45,\,47,\,49,\,51,\,53,\,55 \\
\end{tabular}
\end{ruledtabular}
\end{table}

\subsection{Thermostat and explicit-solvent setup}

Initial thermalisation used a Langevin thermostat in the NVT ensemble ($T=3\,\epsilon/k_B$, $10^{6}$ steps) to distribute reactive ends uniformly. For explicit solvent, WCA beads were inserted inside the cavity; tuning the polymer--solvent interaction relative to the polymer--polymer interaction yields swollen (mutual attraction dominant) or collapsed (self-attraction dominant) states~\cite{p:soddemann2001,p:hoffmann2011,p:ou2015}. A repulsive wall confines all beads. Langevin dynamics is standard for implicit-solvent studies~\cite{p:pastorino2007,p:singh2016}. Explicit-solvent runs are far more expensive each larger microgel requires proportionally more solvent so they were restricted to $N_p=20$ and used only to validate the dry-gel results. 

\begin{figure}[t]
 \centering
 \includegraphics[width=0.95\linewidth]{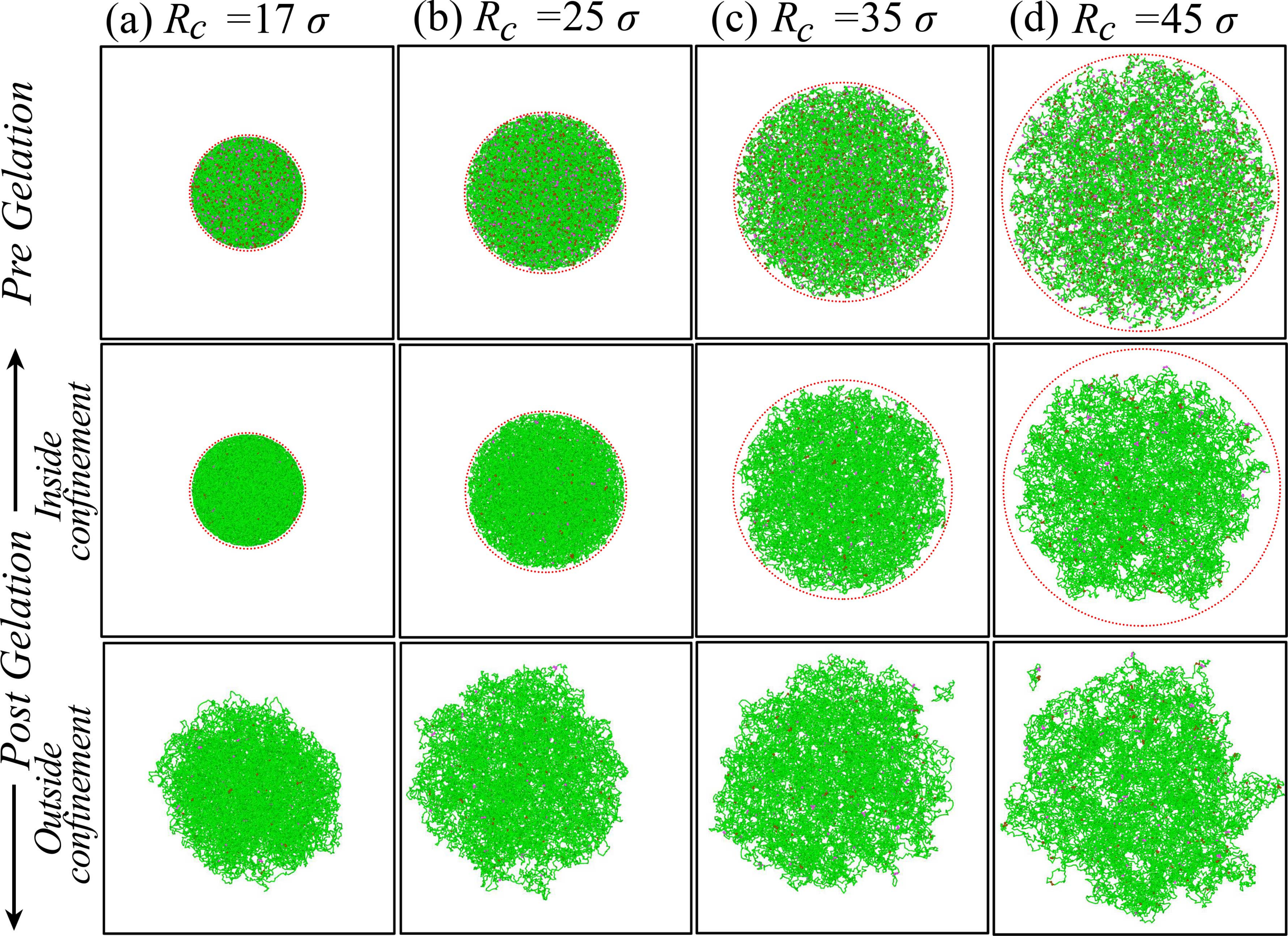}
 \caption{Equilibrium snapshots of pre- and post-gelation states for cavities  (a) $R_c=17\sigma$, (b) $25\sigma$, (c) $35\sigma$, (d) $45\sigma$. Top:  pre-gelation. Middle: after gelation (red dashed line = cavity wall). Bottom:  equilibrium after the wall is removed; strongly confined gels expand  substantially.}
 \label{fig:pre_post_gelation}
\end{figure}

\section{Structure factor: derivation and checks}
\label{si:sq}

The form factor depends on the relative phases of scatterers. With phase $\phi_i=\bm q\cdot\bm R_i$,
\begin{equation}
S(\bm q)=\frac{1}{N^{2}}\sum_{i,j=1}^{N}\cos\!\big[\bm q\cdot(\bm R_i-\bm R_j)\big].
\label{eq:sq1}
\end{equation}
For an isotropic system, averaging over orientations with $\bm q\cdot(\bm R_i-\bm R_j)=qR_{ij}\cos\theta$ gives
\begin{equation}
\big\langle\cos[\bm q\cdot(\bm R_i-\bm R_j)]\big\rangle
=\frac{1}{2}\int_{-1}^{1}\cos(qR_{ij}\beta)\,d\beta
=\frac{\sin(qR_{ij})}{qR_{ij}},
\label{eq:sq2}
\end{equation}
so that
\begin{equation}
S(q)=\frac{1}{N^{2}}\sum_{i,j=1}^{N}\frac{\sin(qR_{ij})}{qR_{ij}},
\label{eq:sq}
\end{equation}
which is Eq.~(5) of the main text. Equivalently, the general (anisotropic) form is
\begin{equation}
S(\bm q)=\frac{1}{N}\sum_{i,j}e^{-i\bm q\cdot(\bm R_i-\bm R_j)}.
\label{eq:sq_exp}
\end{equation}
We evaluate $S(q)$ directly with $q\in[2\pi/L_{\max},2\pi/L_{\min}]$, where $L_{\min}=\sigma$ and $L_{\max}$ is the box size~\cite{b:rubinstein2003}.

\begin{figure}[t]
 \centering
 \includegraphics[width=0.8\linewidth]{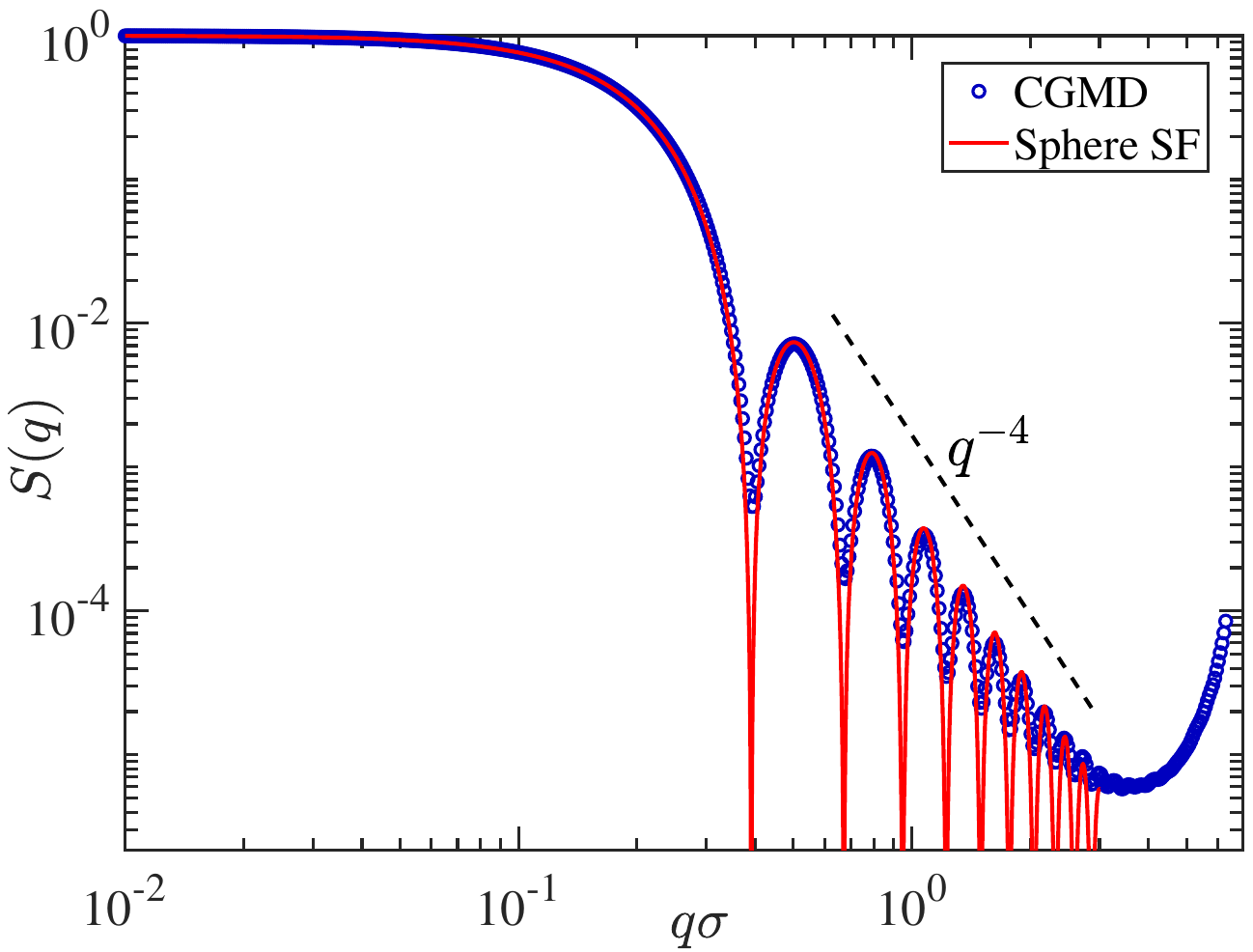}
 \caption{Structure factor of a uniformly filled lattice sphere (blue circles)  with the analytic solid-sphere fit (red line, Eq.~(6) with $I_0=\sigma_f=0$),  reproducing the Porod law $S(q)\sim q^{-4}$.}
 \label{fig:sq_check}
\end{figure}

As a consistency check, a uniformly filled lattice sphere gives the analytic solid-sphere limit of Eq.~(6) (with $\sigma_f=0$, $I_0=0$), reproducing $S(q)\sim q^{-4}$ at large $q$ (Fig.~\ref{fig:sq_check}); a short-distance peak appears near $q\approx2\pi/\sigma$. By Porod's law this power law is the signature of a smooth, uniformly dense surface~\cite{p:schaefer2007}, and it also describes the collapsed (deswollen) gel.

\begin{figure}[t]
 \centering
 \includegraphics[width=0.8\linewidth]{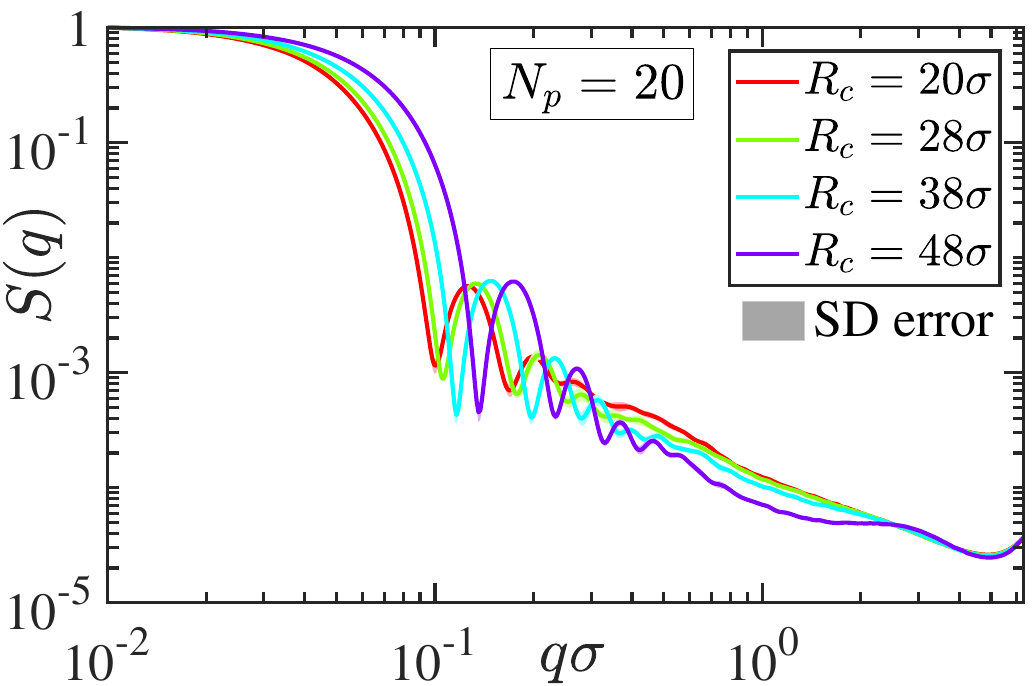}
 \caption{$S(q)$ of the equilibrium microgel ($N_p=20$) for confinement radii  from $R_c=20\sigma$ (blue) to $48\sigma$ (red). The first-peak position, set by  the inverse particle radius, shifts to lower $q$ as the gel grows.}
 \label{fig:structure_factor}
\end{figure}

\begin{figure}[t]
 \centering
 \includegraphics[width=0.8\linewidth]{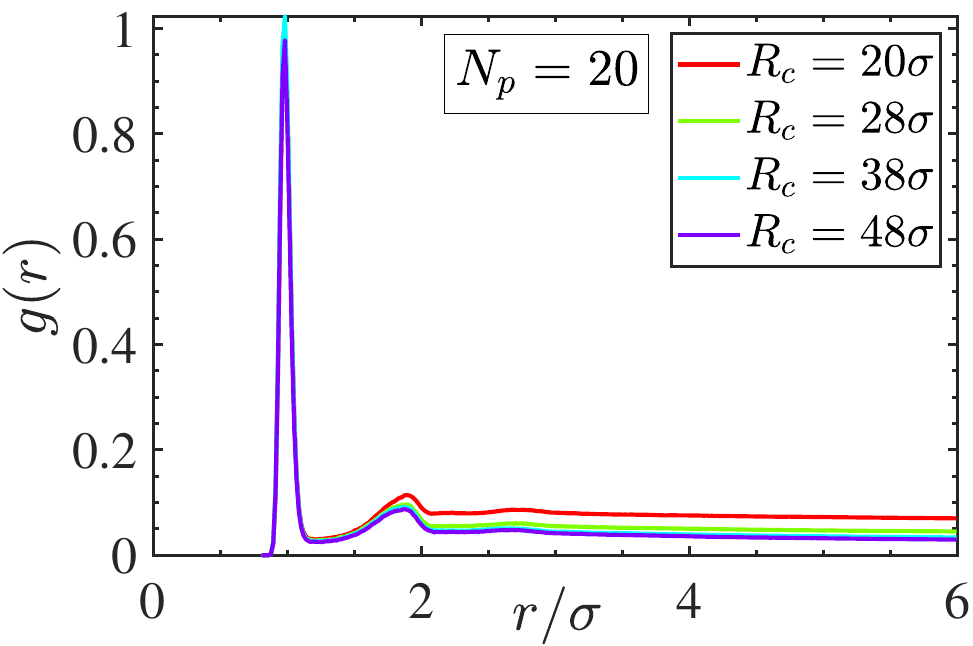}
 \caption{Pair correlation $g(r)$ of dry gels. Blue: smallest cavity (highest sol density); red: largest cavity (lowest density). The first peak at $r=\sigma$ and the distorted second peak near $2\sigma$ indicate amorphous, solid-like packing.  Since the core density $\rho^{*}<1$, $g(r)$ does not saturate to unity.}
 \label{fig:g_of_r}
\end{figure}

\section{Cure-kinetics fit parameters}
\label{si:cure-fit}

\begin{figure}[t]
 \centering
 \includegraphics[width=\linewidth]{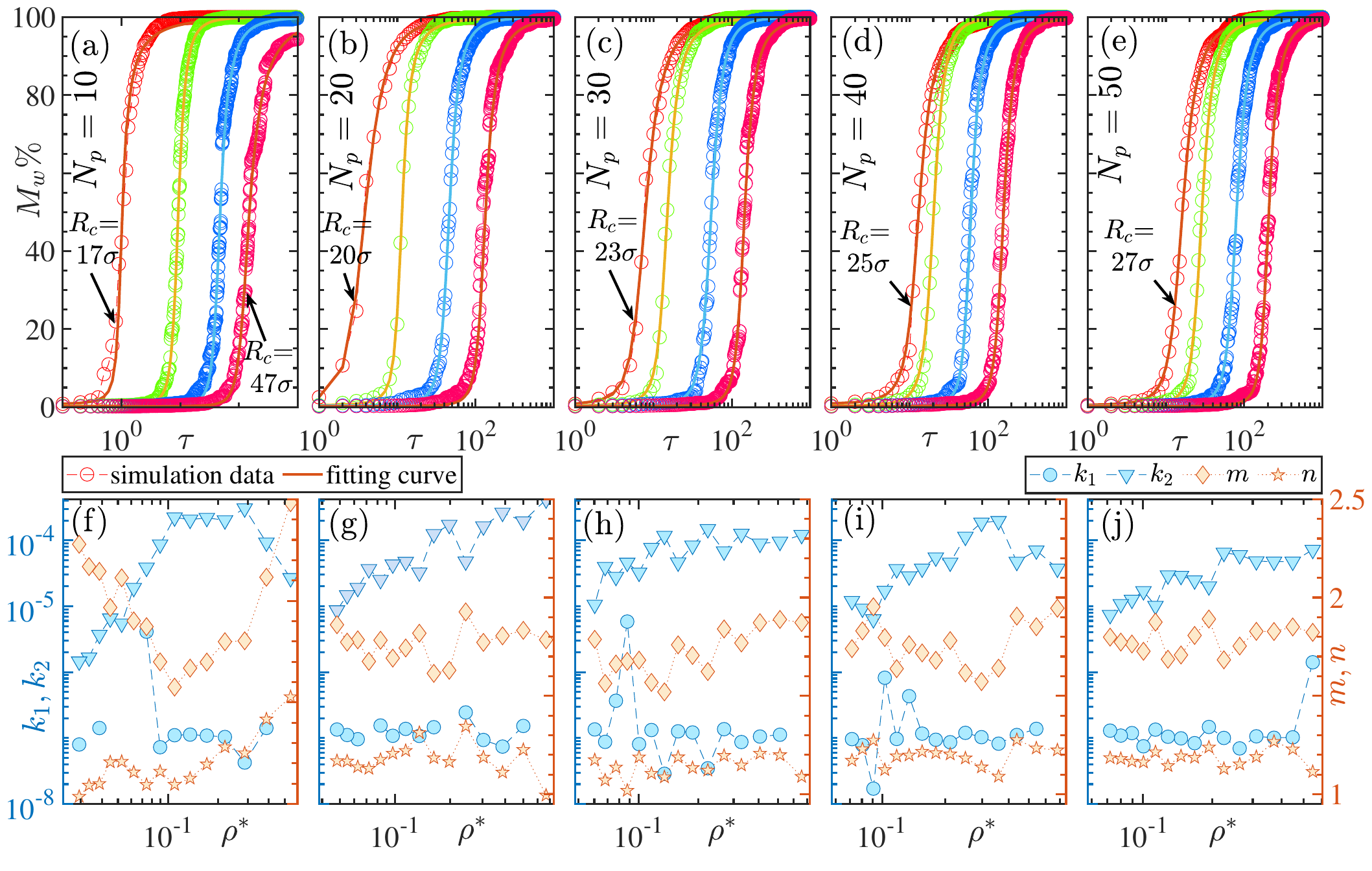}
 \caption{(a)--(e) Conversion versus time $\tau$ for different $N_p$ (symbols),  with the HSV colour scale encoding sol density from high (bottom) to low.  Solid lines: fits to Eq.~\eqref{eq08}. (f)--(j) Fitted parameters:  $\diamond=m$, $\star=n$ (right linear axis); $\triangledown=k_2$, $\circ=k_1$  (left log axis).}
 \label{fig:gelation_datacollapse}
\end{figure}

Figure~\ref{fig:gelation_datacollapse} shows the conversion curves for all chain lengths and densities, overlaid with the numerical solution of Eq.~\eqref{eq08}, together with the fitted rate constants $k_1,k_2$ and exponents $m,n$. Across densities, $k_1\ll k_2$, $m\approx1.8$ and $n\approx1.2$ (main text, Sec.~III~A).

\section{Bond formation and solvent-density collapse}
\label{si:bonds}

\begin{figure}[t]
 \centering
 \includegraphics[width=\linewidth]{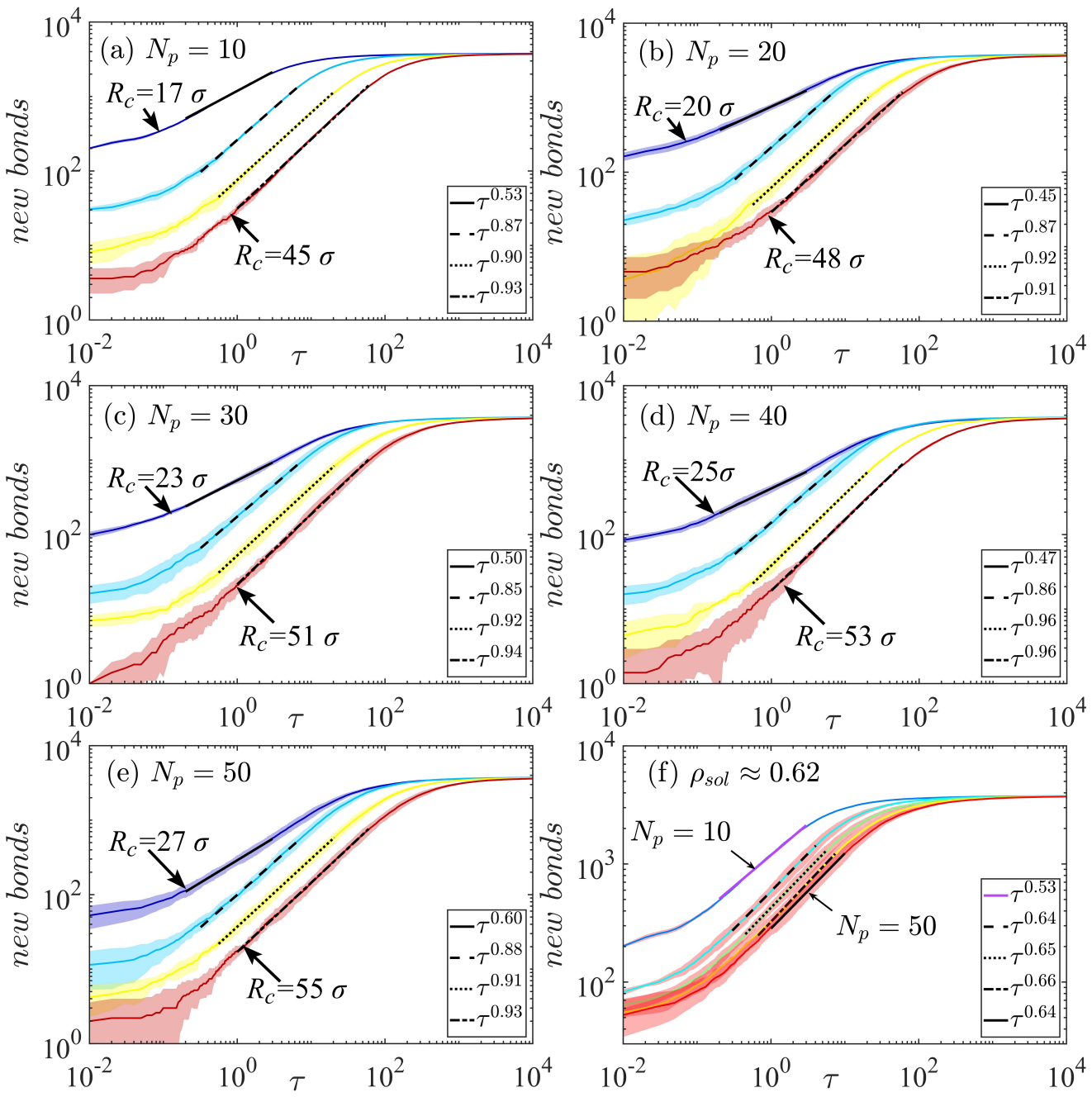}
 \caption{New bonds during gelation for (a)--(e) $N_p=10$--$50$. Colours denote four cavity radii (blue = smallest, red = largest); shaded bands are standard deviations over five runs; solid lines are log--log fits. (f) At fixed density  $\rho_{sol}\approx0.62$, the scaling is independent of $N_p$.}
 \label{fig:creation_of_new_bonds}
\end{figure}

The cumulative number of new bonds grows as a power law $\tau^{\gamma}$ before saturating (Fig.~\ref{fig:creation_of_new_bonds}). The exponent $\gamma$ increases with confinement radius at fixed $N_p$; at fixed sol density ($\rho_{sol}\approx0.62$) the scaling is independent of $N_p$, with only the crossover time depending on chain length and confinement. About $4000$ bonds form from $2560$ reactive ends, independent of $N_p$.

\begin{figure}[t]
 \centering
 \includegraphics[width=0.99\linewidth]{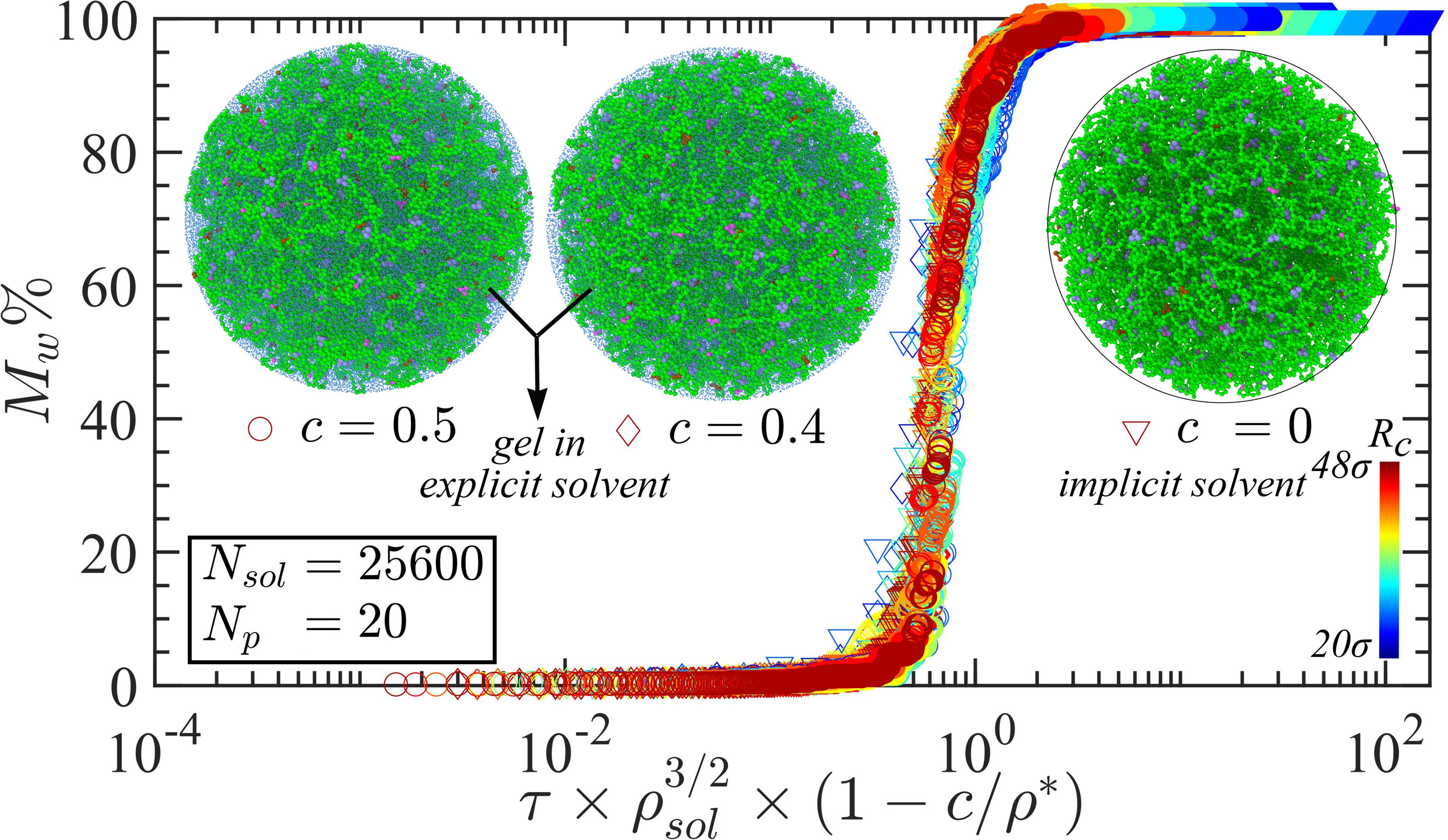}
 \caption{Solvent effect on gelation for $N_p=20$: implicit solvent ($c=0$) and  explicit solvent ($c=0.4,\,0.5$), with $N_{sol}=25600$. Colours denote cavity  radii $R_c=20\sigma$--$42\sigma$. Multiplying time by $\rho_{sol}^{3/2}$ and  normalising by $(1-c/\rho^{*})$ collapses the data.}
 \label{fig:density_datacollapse}
\end{figure}

Explicit-solvent runs ($N_p=20$) show the same three regimes as dry gels but with a longer lag phase. Rescaling time by $\rho_{sol}^{3/2}(1-c/\rho^{*})$, with $\rho^{*}\approx0.6$, collapses dry and wet data (Fig.~\ref{fig:density_datacollapse}), giving $\tau\sim\rho_{sol}^{-3/2}(1-c/\rho^{*})^{-1}$ (main text, Sec.~III~B).

\section{Mean-square displacement across chain lengths}
\label{si:msd}

\begin{figure}[t]
 \centering
 \includegraphics[width=\linewidth]{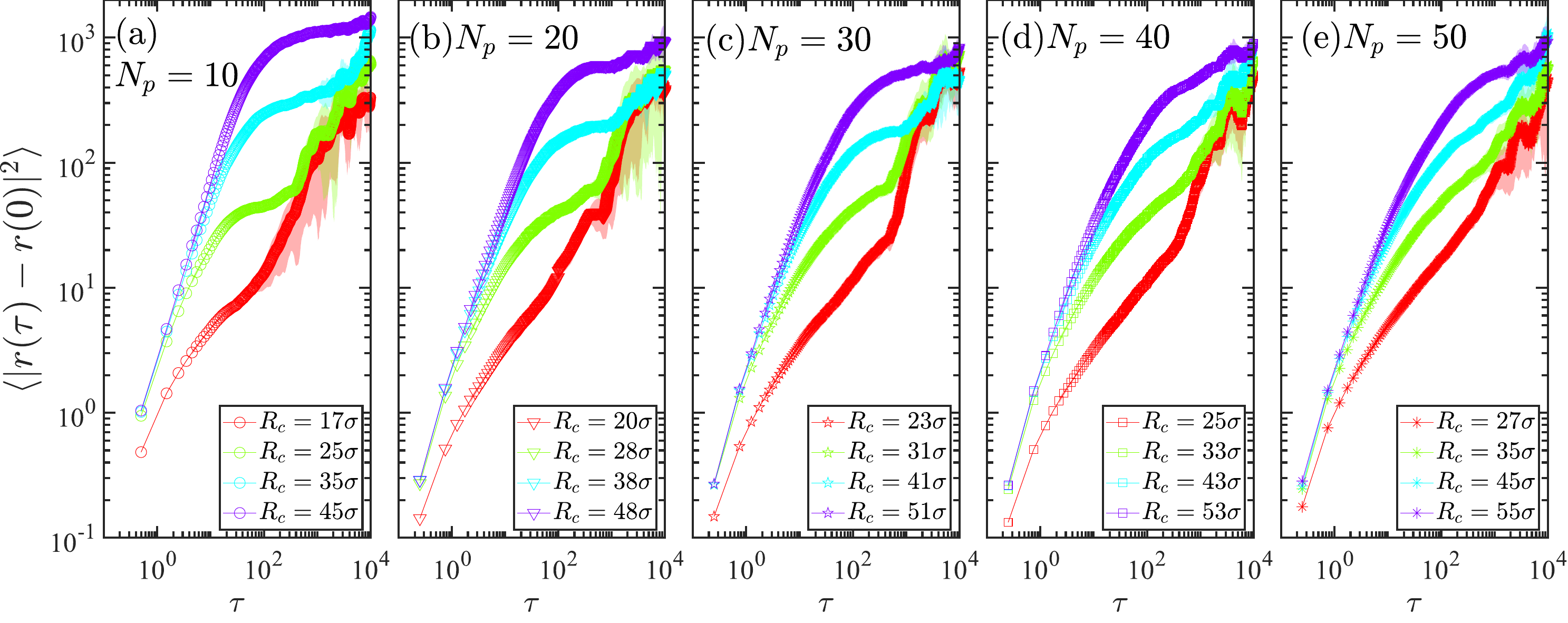}
 \caption{Average MSD during gelation for different cavity radii $R_c$ and chain  lengths $N_p$ (shaded bands: five runs). Gelation causes the MSD to deviate from  diffusive behaviour as chains are arrested.}
 \label{fig:MSD_gelation}
\end{figure}

Figure~\ref{fig:MSD_gelation} shows the MSD during gelation for all $N_p$. After the ballistic regime ($\tau>10^{-1}\tau_{lj}$), low-density systems approach diffusive motion while dense systems are subdiffusive, independent of $N_p$. Over $10^{7}$ steps the MSD does not fully saturate but grows slowly toward the confinement plateau $\sim(2R_c)^{2}$.

\section{Asphericity of the microgel}
\label{si:asphericity}

\begin{figure}[t]
 \centering
 \includegraphics[width=0.95\linewidth]{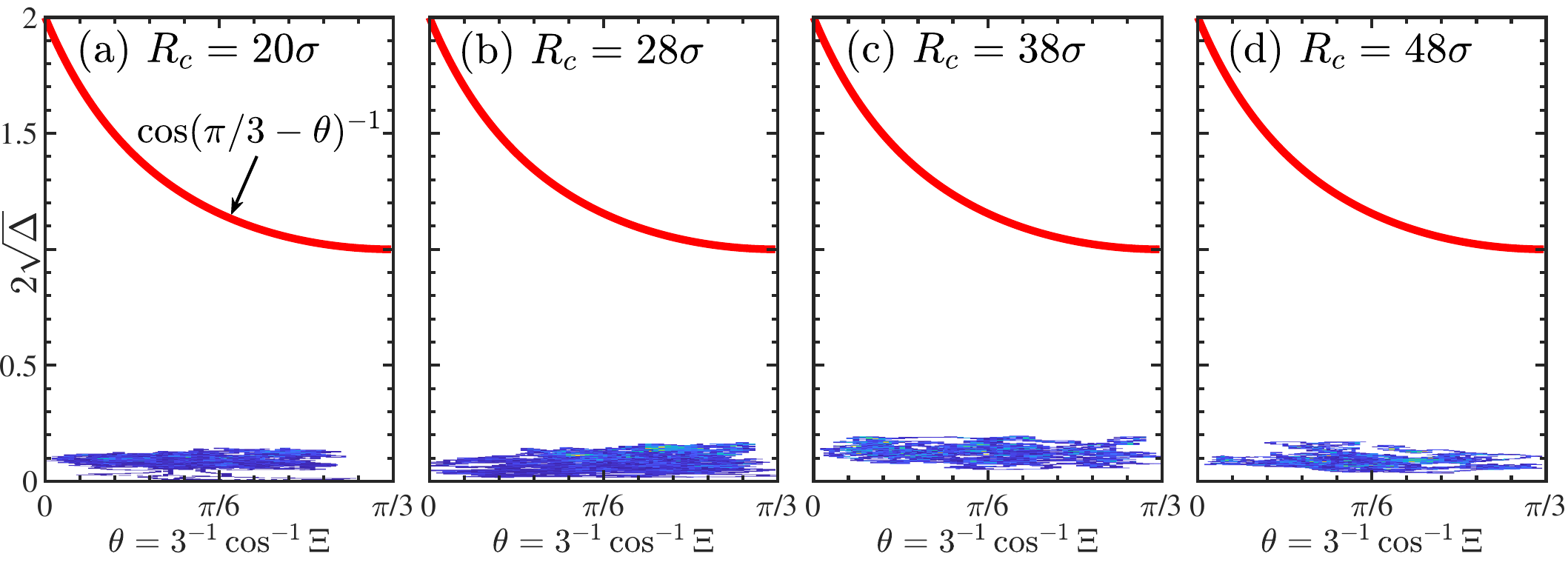}
 \caption{Shape of gels ($N_p=20$) in $(\tilde{\Delta},\theta)$ space via  Eqs.~\eqref{eq:asph01}--\eqref{eq:asph02}. The red line bounds physically  accessible shapes; $2\sqrt{\Delta}\approx0$ indicates spherical particles.}
 \label{fig:gel_aphericity_all}
\end{figure}

From the gyration tensor $Q_{\alpha\beta}$ with eigenvalues $\lambda_i$, the asphericity and its nature are
\begin{eqnarray}
\Delta &=& \frac{3}{2}\,\frac{\mathrm{Tr}\,\hat{Q}^{2}}{(\mathrm{Tr}\,Q)^{2}},
\label{eq:asph01}\\
\Xi &=& \frac{4\,\mathrm{Det}\,\hat{Q}}{\big(\tfrac{2}{3}\mathrm{Tr}\,Q\big)^{3/2}},
\label{eq:asph02}
\end{eqnarray}
where $\hat{Q}$ is the traceless part of $Q$. In the shape space $(\tilde{\Delta},\theta)$ with $\tilde{\Delta}=2\sqrt{\Delta}$ and $\theta=\tfrac{1}{3}\cos^{-1}\Xi$: $\tilde{\Delta}=0$ is a sphere, $\tilde{\Delta}=1$ a rod; $\theta=0$ is oblate, $\theta=\pi/3$ prolate. Our gels lie near $\tilde{\Delta}\to0$ (Fig.~\ref{fig:gel_aphericity_all}), i.e. spherical, which justifies analysing swelling with the Tanaka--Fillmore picture~\cite{p:tanaka1979} and treating the diagonal gyration components as equal.

\vspace{50pt}
\bibliographystyle{apsrev4-1}
\bibliography{bibfile}
\end{document}